\documentclass[conference]{IEEEtran}
\IEEEoverridecommandlockouts

\usepackage{cite}
\usepackage{amsmath,amssymb,amsfonts}
\usepackage{algorithmic}
\usepackage{graphicx}
\usepackage{textcomp}
\usepackage{xcolor}

\usepackage{booktabs}
\usepackage{multirow}
\usepackage{makecell}
\usepackage{pifont}
\usepackage{url}
\usepackage[hidelinks]{hyperref}
\newcommand{\cmark}{\ding{51}}
\newcommand{\xmark}{\ding{55}}

\def\BibTeX{{\rm B\kern-.05em{\sc i\kern-.025em b}\kern-.08em
    T\kern-.1667em\lower.7ex\hbox{E}\kern-.125emX}}
\begin{document}

\title{ MDG-Net: Recovering Disrupted Plasma Density Signals for the EAST Tokamak\\
\thanks{* Corresponding author: Ting Lan, Jin Tang} 
}

\author{ Xiao Wang$^1$, Jiale Hu$^1$, Hao Si$^1$, Guangxin Cui$^1$, Dijia Gu$^2$, Ting Lan*$^3$, Yunxiang Xiang$^3$, \\ 
    Jianghao Wang$^3$, Guosheng Xu$^3$, Jin Tang*$^1$ \\ 
1. School of Computer Science and Technology, Anhui University, Hefei 230601, China \\ 
2. Stony Brook Institute at Anhui University, Anhui University, Hefei 230601, China \\ 
3. Institute of Plasma Physics, Chinese Academy of Sciences, Hefei 230031, China 
}

% \author{\IEEEauthorblockN{1\textsuperscript{st} Given Name Surname}
% \IEEEauthorblockA{\textit{dept. name of organization (of Aff.)} \\
% \textit{name of organization (of Aff.)}\\
% City, Country \\
% email address or ORCID}
% \and
% \IEEEauthorblockN{2\textsuperscript{nd} Given Name Surname}
% \IEEEauthorblockA{\textit{dept. name of organization (of Aff.)} \\
% \textit{name of organization (of Aff.)}\\
% City, Country \\
% email address or ORCID}
% \and
% \IEEEauthorblockN{3\textsuperscript{rd} Given Name Surname}
% \IEEEauthorblockA{\textit{dept. name of organization (of Aff.)} \\
% \textit{name of organization (of Aff.)}\\
% City, Country \\
% email address or ORCID}
% \and
% \IEEEauthorblockN{4\textsuperscript{th} Given Name Surname}
% \IEEEauthorblockA{\textit{dept. name of organization (of Aff.)} \\
% \textit{name of organization (of Aff.)}\\
% City, Country \\
% email address or ORCID}
% \and
% \IEEEauthorblockN{5\textsuperscript{th} Given Name Surname}
% \IEEEauthorblockA{\textit{dept. name of organization (of Aff.)} \\
% \textit{name of organization (of Aff.)}\\
% City, Country \\
% email address or ORCID}
% \and
% \IEEEauthorblockN{6\textsuperscript{th} Given Name Surname}
% \IEEEauthorblockA{\textit{dept. name of organization (of Aff.)} \\
% \textit{name of organization (of Aff.)}\\
% City, Country \\
% email address or ORCID}
% }

\maketitle

\begin{abstract}
Electron density is key for tokamak operation. On EAST, the POINT diagnostic measures it as eleven line-integrated channels. A channel is occasionally corrupted. Since corruption can span the whole window, it cannot be recovered from its own history, only from correlated variables. Existing time-series models mix all variables implicitly and lack explicit structure for when a variable is trustworthy, so clean information is easily contaminated during recovery. We propose MDG-Net (Mask-Derived Graph Network), which takes density and associated control signals as inputs. It first imputes corrupted channels from intact ones, then decomposes the density sequence into trend and frequency components and extracts three priors. It compresses 40 control signals into 10 features entering only the trend branch as sources. The mask-derived channel subgraph makes information transfer explicit, and its Kronecker product with a causal temporal subgraph gives each graph expert a directed graph explicit in variable and time, yielding an initial reconstruction. A conditioned bridge module then refines it with Heun updates, and supervision acts only on corrupted variables. We build EP-593 from 593 EAST discharges. MDG-Net attains MSE 0.0102 and MAE 0.0496 at corrupted positions, best among ten compared methods. With 8 of 11 channels corrupted, MSE is only 0.0139 higher than under three-channel corruption.
The source code will be released on \textcolor{red}{\url{https://github.com/Event-AHU/OpenFusion}} 
\end{abstract}

\begin{IEEEkeywords}
tokamak, density recovery, unidirectional graph, explicit modeling, bridge refinement
\end{IEEEkeywords}

\section{Introduction}

\begin{figure*}[!t]
\centering
\includegraphics[width=\textwidth]{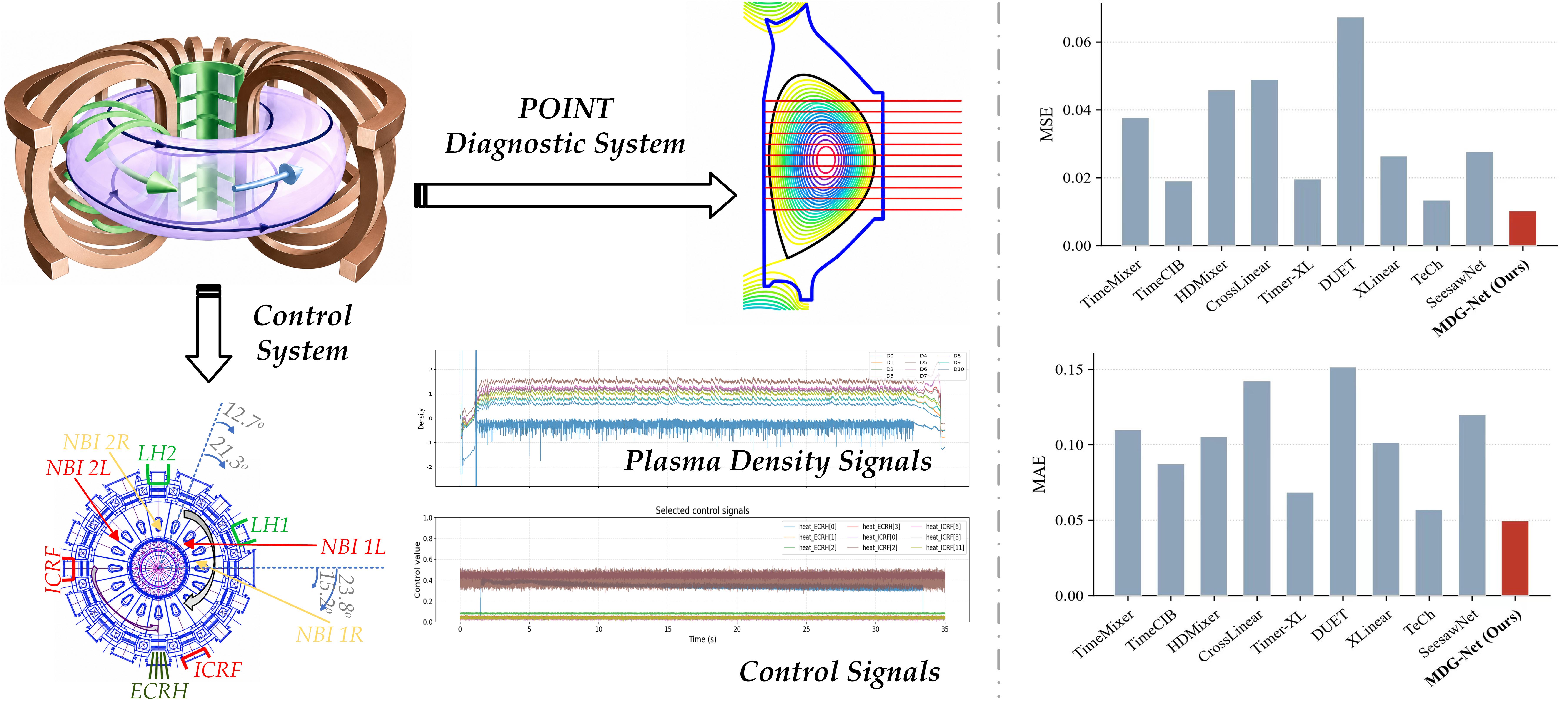}
\caption{Data sources and quantitative comparison on the EAST tokamak. 
(left) The physical data sources, where the POINT diagnostic system measures the multi-channel density signals and the control system provides synchronized engineering control signals. 
(right) The quantitative comparison of the recovery performance (MSE and MAE) between the proposed MDG-Net and baseline models.}
\label{fig:overview}
\end{figure*}

Electron density is one of the key profile quantities for tokamak operation, since it directly affects confinement, stability, and real-time control. On EAST, the POINT (POlarimeter-INTerferometer) diagnostic provides eleven-channel line-integrated electron density measurements with microsecond time resolution~\cite{zou2016point,zhu2018point}. In practical discharges, however, one or more channels frequently become unreliable because of noise, insufficient laser energy, or other measurement faults~\cite{zhang2023phase,wang2025fault}. Such corrupted channels compromise downstream density-profile inversion and plasma-state analysis. Channel-level recovery is challenging because the corruption is highly random in time. Within a single channel, it is often difficult to tell which samples remain valid, and the information is frequently damaged over the whole time span. Fortunately, the eleven POINT channels are strongly coupled, and the engineering control signals are correlated with the density evolution, so both the lossless channels and the control signals can serve as information sources for recovery, as illustrated in the left part of Fig.~\ref{fig:overview}.

In recent years, deep learning has significantly advanced time-series analysis. General time-series models have evolved from statistical baselines such as ARIMA~\cite{ARIMA} to MLP-based mixers and Transformer backbones, such as TimeMixer\cite{wang2024timemixer} and Timer-XL\cite{liu2025timerxl}, which support both forecasting and imputation. Spatio-temporal graph neural networks further provide a relational framework for jointly modeling temporal dynamics and inter-variable dependencies, and graph-based imputation methods such as GRIN\cite{GRIN}, SPIN\cite{SPIN}, and PriSTI \cite{PriSTI}propagate information across variables to reconstruct missing entries. More recently, diffusion and bridge models have also been used for time-series imputation and generation, in which some researchers improve missing-value reconstruction through conditional generation or by learning a stochastic path from a prior to the data distribution~\cite{tashiro2021csdi,chen2023sb,hamdouche2023sb,park2026timebridge}.

As deep learning for time-series analysis has matured, many researchers have also introduced it into nuclear fusion, including disruption prediction~\cite{kates2019predicting} and real-time magnetic control~\cite{degrave2022magnetic}. In addition, for density diagnostics, the correlation among POINT channels has been exploited for fault handling, but existing work stops at detection or simple cleaning. TDGS formulates multi-channel data cleaning as a binary classification of inter-channel physical similarity and demonstrates it on POINT, yet it identifies dirty data rather than reconstructing the damaged waveform~\cite{tdgs2018}. A LightGBM-based detector compares HCN and POINT readings against model predictions to flag abnormal density signals in real time, with the goal of isolating faulty measurements rather than recovering the eleven POINT channels~\cite{wang2025fault}. The closest precedent is RT-TDGS, which identifies erroneous POINT channels in real time and interpolates the corrupted segments from adjacent normal channels inside its cleaning pipeline~\cite{rttdgs2026}, its restoration is a simple neighbor-based interpolation step rather than a dedicated channel-level recovery model. To the best of our knowledge, no existing work designs a model specifically for channel-level recovery of corrupted POINT density time series.

Although the above time-series models achieve good accuracy on many general time-series tasks, corrupted POINT density recovery has its own characteristics and therefore requires a model specifically designed for this task. There are three main reasons. 
\textbf{First}, most multivariate time-series models, including graph-based and diffusion-based imputation methods, mix all variables implicitly at every time step and lack an explicit structure that states when a channel may be trusted. When a channel is corrupted, its erroneous information may flow back into the lossless channels and contaminate the information sources, reducing the credibility of the recovery results. 
\textbf{Second}, existing imputation methods typically mask a random subset of time points within a window and reconstruct them using the remaining observations of the same variable as information sources. In real diagnostics, however, it is difficult to determine which time points of a damaged channel remain valid and which do not, and the damage often spans the whole time range. Therefore, directly recovering the complete damaged channel is closer to the engineering setting and is substantially harder. 
\textbf{Third}, the control signals contain substantial noise and cannot be used directly as auxiliary signals, therefore, a dedicated filtering mechanism is required. In addition, for fusion experiments that demand extremely high accuracy, a single recovery pass is often insufficient, and a second refinement of the initial recovery result is needed.

In this work, we propose the \textbf{MDG-Net} (Mask-Derived Graph Network), a density recovery network whose directed graph is derived from a channel-level binary mask that marks whether each density channel is corrupted. We use the reliable structural prior provided by the mask itself, namely, lossless density channels can act as information sources, corrupted channels should only receive, and control signals should serve as auxiliary sources only. MDG-Net first imputes the corrupted channels from the lossless ones with a channel-aware weighted aggregation. The imputed sequence is then decomposed into a trend component and a frequency component, and three priors are extracted to summarize the trend, spectrum, and statistics of the whole window. The forty control signals are compressed into ten feature variables and enter only the trend branch as message sources. The channel subgraph obtained from the mask makes the direction of information transfer explicit, and its Kronecker product with a causal temporal subgraph gives each of the two GAT experts a directed graph that is explicit in both variables and time. After decoding into an initial reconstruction, a conditioned bridge module refines it with Heun second-order updates. Supervision acts only at corrupted positions.

To validate the effectiveness of our framework, we further build \textbf{EP-593}, a benchmark dataset from 593 EAST discharges, containing eleven POINT density channels and forty synchronized control signals. On this benchmark, under random corruption of one to three channels, MDG-Net attains an MSE of 0.0102 and an MAE of 0.0496 at the corrupted positions, achieving the best performance among the models compared in this paper, as shown in the right part of Fig.~\ref{fig:overview}. We further verify robustness by gradually increasing the number of corrupted channels. With three fixed corrupted channels, the MSE is 0.0117, and when 8 of the 11 channels are corrupted, the MSE only increases from 0.0117 to 0.0256, showing that our model has good robustness and does not collapse as more channels are lost.

To sum up, the main contributions are summarized as follows: 
\begin{itemize}
    \item We formulate channel-level electron density recovery for EAST POINT diagnostics and construct EP-593, a benchmark dataset based on 593 real discharges with synchronized density and control signals.
    \item We propose a mask-derived fixed directed graph that makes information transfer explicit in both variable and time dimensions. Lossless channels and compressed control signals act as sources, while corrupted channels only receive, preventing corrupted estimates from contaminating lossless channels.
    \item We design a dual-expert recovery architecture with trend/frequency decomposition, three global priors, control-signal compression, and a conditioned bridge refinement module with Heun updates. Supervision is applied only at corrupted positions.
\end{itemize}

% The remainder of this paper is organized as follows. Section~II reviews related work. Section~III details the proposed MDG-Net. Section~IV introduces the EP-593 dataset and presents the experimental results on it, and Section~V concludes the paper.

\section{Related Works}

\subsection{Deep Learning for Nuclear Fusion}

Deep learning has been increasingly applied to fusion tasks, such as disruption prediction~\cite{kates2019predicting}, real-time plasma control~\cite{degrave2022magnetic}, magnetic equilibrium reconstruction~\cite{lu2023fast}, diagnostic denoising~\cite{correa2024deep}, and neural-network-based turbulent transport modeling~\cite{vandeplassche2020fast}. Recent work further explores multivariate time-series modeling for fusion diagnostic signals: HGTS-Former applies hierarchical hypergraph modeling to capture temporal patterns and inter-variable dependencies~\cite{si2026hgtsformerhierarchicalhypergraphtransformer}, and FusionMMT proposes the first unified multimodal and multitask framework for tokamak plasma diagnostics~\cite{chen2026fusionmmt}. These studies show the potential of deep learning across plasma diagnostics, modeling, and control.

POINT density measurements are among the key diagnostic signals on EAST and are important for many downstream fusion tasks. For example, Shen et al. perform electron density profile inversion with KAN and neural networks using density signals~\cite{kan2024density}. In practice, however, measurement errors caused by insufficient laser energy and noise degrade the reliability of density signals. TDGS formulates multi-channel data cleaning as a binary classification of inter-channel physical similarity to identify dirty data~\cite{tdgs2018}. Y. Wang et al. develop a LightGBM detector that compares HCN and POINT readings with model predictions to flag abnormal density signals in real time~\cite{wang2025fault}. RT-TDGS identifies erroneous channels in real time within its cleaning pipeline and interpolates corrupted segments from adjacent normal channels~\cite{rttdgs2026}. Y. F. Wang et al.~\cite{zhang2023phase} propose an SVM-based method that automatically detects and corrects fringe jumps, improving the reliability of density measurements. Unlike existing methods that only detect corruption of POINT density signals or only recover specific corruption patterns, this work focuses on recovering the complete corrupted electron density time series, and establishes a benchmark dataset and a strong reconstruction model for more reliable recovery of experimental density signals.

\subsection{Development of Time Series Models}

Time series analysis relies mainly on statistical and deep learning models~\cite{Kim2025TSF}. ARIMA~\cite{ARIMA} is a representative statistical baseline, and with the growth of deep learning a large number of deep time-series models have appeared~\cite{Houssein2025Artificial}. Among MLP-based methods, TimeMixer~\cite{wang2024timemixer} mixes decomposed seasonal and trend components at multiple scales, HDMixer~\cite{HDMixer} extends patch boundaries and models short-term, long-term, and cross-variable dependencies with pure MLPs, CrossLinear~\cite{CrossLinear} injects a cross-correlation embedding so that exogenous variables can be used directly, XLinear~\cite{chen2026xlinear} filters the temporal and variable dimensions with two gating modules, and DUET~\cite{qiu2025duet} clusters sub-series and channels before extracting cluster patterns. TeCh~\cite{TeCh} replaces standard decentralized attention with a centralized MLP-based module (CoTAR), reducing the quadratic complexity of channel interactions to linear while keeping the Transformer backbone. On the Transformer side, Timer-XL~\cite{liu2025timerxl} adopts a decoder-only backbone and generalizes next-token prediction to the multivariate case, and SeesawNet~\cite{seesawnet2026} balances common and specific dependencies under non-stationarity. TimeCIB~\cite{choi2024conditional} recovers missing entries under a conditional information bottleneck with a recurrent backbone.

\subsection{Development of Spatio-Temporal Graph Neural Networks}

Spatio-temporal GNNs provide a graph-based framework for jointly modeling temporal dynamics and inter-variable dependencies~\cite{GNN4TSSurvey}. By treating sensors or variables as nodes, they bring relational structure into time series analysis~\cite{ASTGCN}. Early forecasting methods combine graph convolution with recurrent or temporal convolutional modules, as in DCRNN and STGCN~\cite{DCRNN,STGCN}. Adaptive adjacency and graph structure learning then reduce the reliance on a predefined topology~\cite{WaveNet,MTGNN,AGCRN,GTS}, and SAGDFN extends this line to large-scale node sets by learning a scalable adaptive graph diffusion~\cite{jiang2024sagdfn}. Other methods introduce dynamic graph generation and spatial--temporal graph fusion for traffic forecasting~\cite{DGCRN,STFGNN}, while spectral processing and differential-equation-based graph modeling offer alternative formulations~\cite{StemGNN,STGODE}.

Beyond forecasting, graph attention and relational learning have been applied to multivariate time-series anomaly detection~\cite{MTAD-GAT,GDN,GReLeN}, combining inter-variable dependency modeling with predictive or generative learning. For missing-value imputation, GRIN and SPIN use graph-based propagation to reconstruct incomplete multivariate series~\cite{GRIN,SPIN}, whereas PriSTI integrates graph-based spatial modeling into conditional diffusion~\cite{PriSTI}. Beyond graph propagation and diffusion, collaborative imputation jointly estimates multiple missing cells with convergence guarantees when several entries are absent at the same time~\cite{sun2025collaborative}. Temporal graph representations have also been used for classification, with MTS2Graph and TodyNet modeling relations between extracted patterns or time-dependent variable interactions~\cite{MTS2Graph,TodyNet}. These studies demonstrate the applicability of relational graph modeling across forecasting, anomaly detection, imputation, and classification.

\section{Methodology}

\begin{figure*}[!t]
\centering
\includegraphics[width=0.95\linewidth]{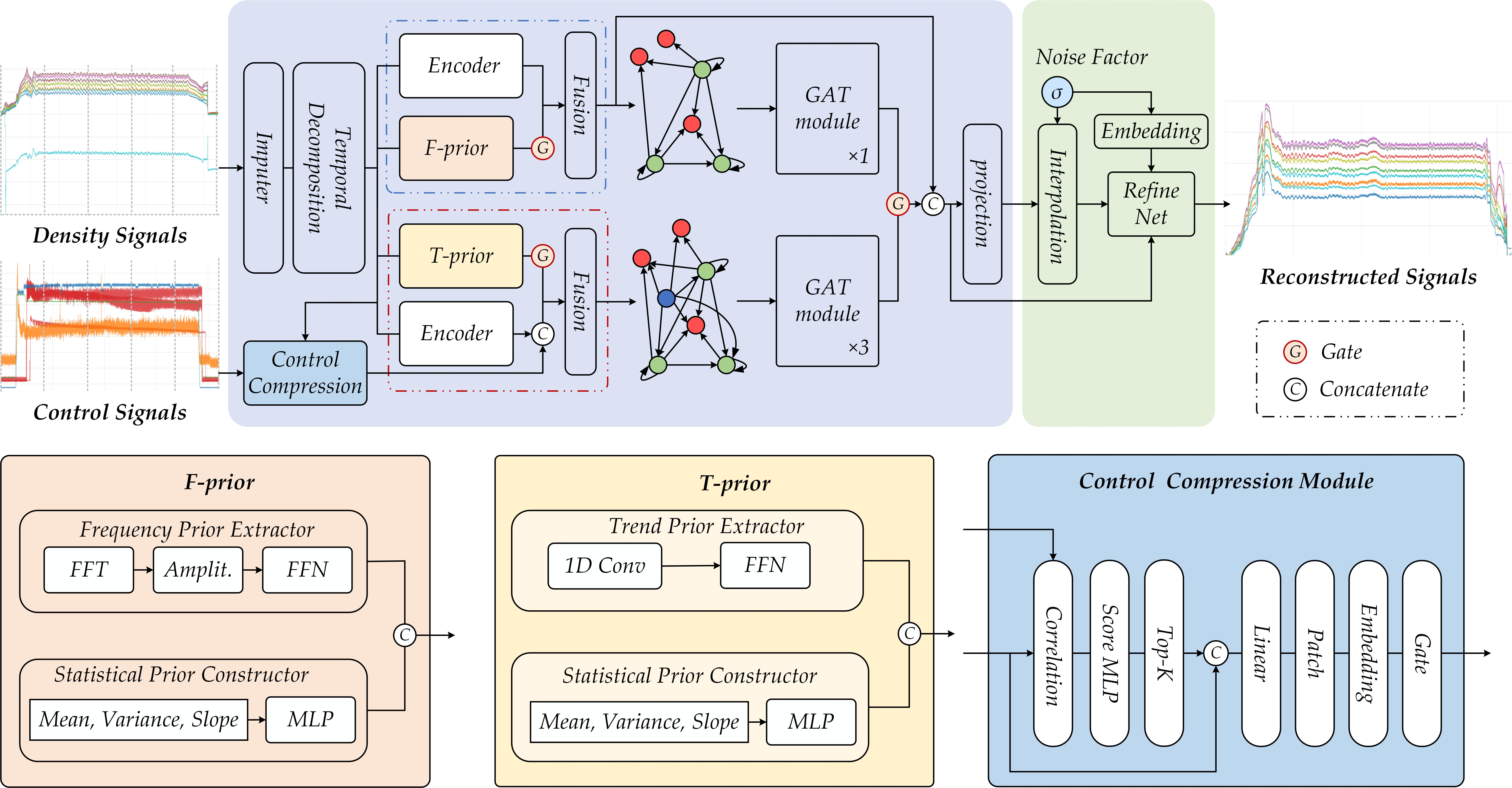}
\caption{Overall architecture. The masked input is imputed, decomposed into trend and frequency branches, enriched with priors and combined with compressed control features. The two branches are modeled by graph-attention experts over a fixed directed graph, fused and then refined by a bridge module.}
\label{fig:framework}
\end{figure*}

\subsection{Problem Formulation}

In EAST tokamak discharges the data of a diagnostic channel can be corrupted, and this paper recovers the line-integrated electron density of POINT (POlarimeter-INTerferometer) from observations with incomplete channels.

Let the series have length \(L\). The density signals are \(\mathbf{X}\in\mathbb{R}^{L\times C_e}\) with \(C_e=11\) POINT channels, and the auxiliary control signals are \(\mathbf{U}\in\mathbb{R}^{L\times C_x}\), where the \(C_x=40\) engineering variables cover pellet injection, SMBI, ECRH, ICRF, LHW, NBI and the coil currents, as listed in Table~\ref{tab:control}.

The corruption is a channel-level mask \(\mathbf{m}\in\{0,1\}^{C_e}\), where \(m_c=1\) marks an intact channel and \(m_c=0\) a channel lost at every time step. A corrupted channel is untrustworthy and cannot be filled from its own history, so it is recovered across channels only, and the input is \(\mathbf{X}_{\text{masked}}=\mathbf{X}\odot\mathbf{m}^\top\) with the mask broadcast along time.

We learn a mapping \(\hat{\mathbf{X}}=f_\theta(\mathbf{X}_{\text{masked}},\mathbf{U},\mathbf{m})\) that keeps the intact channels and estimates the corrupted ones, trained with a reconstruction loss on the corrupted positions only, Section~\ref{sec:loss}.

\subsection{Overview} 
MDG-Net has three stages (Fig.~\ref{fig:framework}). The masked input is imputed, decomposed into a trend and a frequency component, and augmented with trend, frequency and statistical priors, while the \(40\) control signals are compressed into \(10\) control features, injected only into the trend branch. The two branches are then cut into patches and converted to tokens, processed and fused by their own graph-attention modules over the directed graph, with the frequency branch acting only as an auxiliary correction. Finally, the fused representation is decoded into an initial reconstruction and refined by a conditioned bridge that outputs the recovered result.

\subsection{Data Preprocessing and Embedding}
\label{sec:input}

\subsubsection{Channel-Aware Imputation}
\label{sec:impute}

Because the density data are themselves consistent, the corrupted channels are first initialized by a weighted average of the intact ones. To this end we introduce learnable logits \(\boldsymbol{\ell}\in\mathbb{R}^{C_e\times C_e}\) for every pair of a target channel \(c\) and a source channel \(s\), and the weight is a masked softmax that keeps only the sources with \(s\neq c\) and \(m_s=1\) and renormalizes over the remaining ones, that is \(w_{c,s}\propto\exp(\ell_{c,s})\). The estimate at a corrupted position is then the convex combination \(\hat{x}_{t,c}=\sum_s w_{c,s}x^{\text{masked}}_{t,s}\) of those intact sources. The imputed sequence \(\tilde{\mathbf{X}}\) keeps the observations of the intact channels and takes this estimate elsewhere.

Self-connections are removed before the softmax, so a corrupted channel cannot read its own placeholder. The logits are shared over batch and time, which lets the module learn one global spatial mixing pattern, and the module interpolates in space only.

\subsubsection{Temporal Decomposition and Tokenization}
\label{sec:decomp}

We use a moving average of window \(K_{\text{avg}}=25\) and stride 1 to obtain the trend \(\mathbf{X}^{(t)}=\mathrm{AvgPool}(\tilde{\mathbf{X}})\), and the residual \(\mathbf{X}^{(f)}=\tilde{\mathbf{X}}-\mathbf{X}^{(t)}\) is the high-frequency component. The average ignores edge padding and is normalized over valid steps only, so the boundaries are not dragged toward zero. After the decomposition the trend component is smooth across neighbouring patches, while the high-frequency residual carries the periodic structure and the transients.

After this, both components are cut into \(T=L/P\) non-overlapping patches of length \(P=25\) and projected to \(d\) dimensions by two linear layers that share no parameters, giving the token sequences of the trend and the frequency branch.

\subsubsection{Prior Extraction}
\label{sec:priors}

A single patch covers only \(P\) samples, so we add per-channel global information as three prior streams: a trend prior and a frequency prior, each tied to its own branch, and a statistical prior used by both. Each stream is scaled by a learnable gate \(\mathrm{sig}(\omega)\), where \(\mathrm{sig}\) is the sigmoid function, then concatenated with the embedded component tokens and sent to the fusion layer, which yields the node features of the graph network.

\emph{Trend prior.} The trend prior starts from the trend component \(\mathbf{X}^{(t)}\) and convolves along time, one variable at a time: every variable uses \(d\) kernels of length \(7\) so that the variables are not mixed. To let the prior carry the information of the whole window rather than of a single token, the convolution result is pooled along time and then mapped to \(d\) dimensions by a two-layer FFN shared across variables,
\begin{equation}
    \mathbf{P}^{(t)}=
    \mathrm{FFN}^{(2)}\!\Big(
    \mathrm{Pool}\big(\mathrm{DWConv}(\mathbf{X}^{(t)})\big)
    \Big)\in\mathbb{R}^{C_e\times d},
    \label{eq:trend_prior}
\end{equation}
where \(\mathrm{Pool}\) is the average pooling along time, \(\mathrm{DWConv}\) is the per-variable convolution described above, and \(\mathrm{FFN}^{(2)}\) denotes two fully connected layers. The time axis has already been averaged out, so the vector is replicated over the \(T\) tokens of that variable.

\emph{Frequency prior.} The frequency prior describes the spectral shape of the periodic component and is built in three steps. First, the frequency component \(\mathbf{X}^{(f)}\) is transformed along time by a real-valued Fourier transform and its amplitude spectrum is taken. The DC component only repeats the level of the trend, so it is discarded and only the \(F-1\) non-DC bins are kept, where \(F\) is the number of frequency bins of the real-valued Fourier transform, giving \(\mathbf{A}\in\mathbb{R}^{C_e\times(F-1)}\). Second, the amplitude spectrum of every variable in that sample is divided by its mean over the non-DC bins, which removes the influence of the overall energy,
\begin{equation}
    \tilde{\mathbf{A}}=\frac{\mathbf{A}}{\frac{1}{F-1}\sum_{f}A_{:,f}}.
    \label{eq:freq_prior_a}
\end{equation}
Third, \(\tilde{\mathbf{A}}\) is compressed by a logarithm, pooled to \(32\) bins and mapped to \(d\) dimensions by two fully connected layers,
\begin{equation}
    \mathbf{P}^{(f)}=
    \mathrm{FFN}^{(2)}\!\Big(
    \mathrm{Pool}\big(\log\tilde{\mathbf{A}}\big)
    \Big)\in\mathbb{R}^{C_e\times d}.
    \label{eq:freq_prior_P}
\end{equation}

\emph{Statistical prior.} The statistical prior summarizes the whole window by the mean, the variance and the endpoint slope of every variable, and a two-layer MLP maps them to \(d\) dimensions,
\begin{equation}
    \mathbf{S}=
    \mathrm{MLP}\!\big(
    [\boldsymbol{\mu},\;\dot{\mathbf{x}},\;\mathbf{v}]
    \big)\in\mathbb{R}^{C_e\times d},
    \label{eq:stat_prior}
\end{equation}
where \(\boldsymbol{\mu}\) and \(\mathbf{v}\) are the mean and the variance of every variable over the window and \(\dot{\mathbf{x}}=(\mathbf{x}_{L}-\mathbf{x}_{1})/(L-1)\) is the endpoint slope. The statistical prior is fed to both the trend and the frequency branch, and the two MLPs are independent and share no parameters. All three priors are concatenated with the node features rather than added, and the fusion layer fuses them.

\begin{figure*}[!t]
\centering
\includegraphics[width=0.98\textwidth]{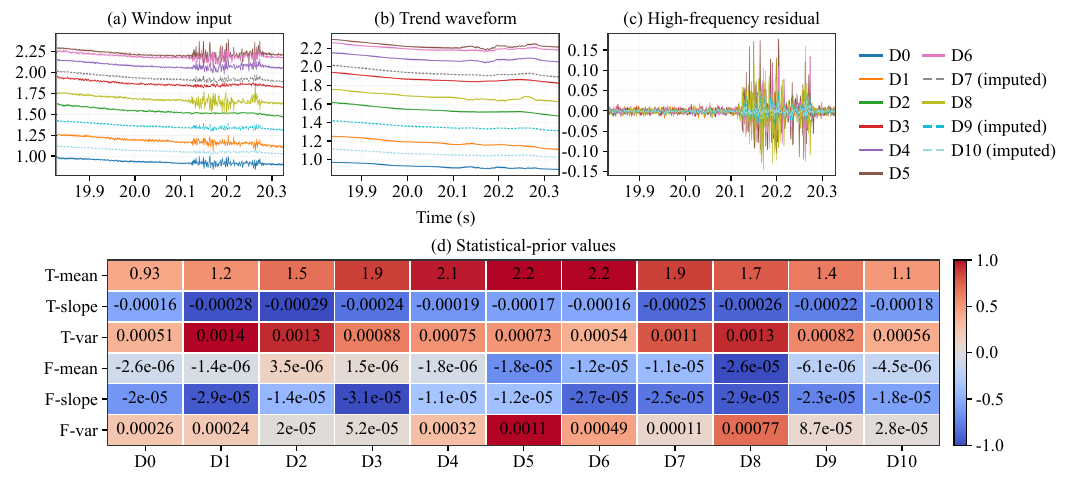}
\caption{Quantities that the prior branch reads from one window of $500$ samples, i.e.\ $t=19.830$--$20.330$\,s of discharge \#99031 at a $1$\,kHz sampling rate. (a) The window as the model receives it, $11$ density channels stacked vertically. The corrupted channels $D_7$, $D_9$ and $D_{10}$ are dashed and their curve is the imputation from the intact channels. (b) Trend component, obtained by a moving average of the window in (a). (c) High-frequency residual $\mathbf{X}^{(f)}$ in the time domain, obtained as the window minus its moving average. (d) The six statistical summaries of every channel, with the physical value written in each cell. The rows T-mean, T-slope and T-var are the mean, endpoint slope and variance of the trend component $\mathbf{X}^{(t)}$, and F-mean, F-slope and F-var are the same three statistics of the residual $\mathbf{X}^{(f)}$. The colour of a cell encodes the value normalised within its row.}
\label{fig:priors}
\end{figure*}

Fig.~\ref{fig:priors} shows the inputs that the three prior modules read from one window.

\subsubsection{Control-Signal Compression}
\label{sec:control}

The \(40\) control variables are noisy and far more numerous than the \(11\) density signals, so injecting them directly would drown the density signal. We first compute three statistics for every control variable \(u\), namely the mean \(\mu_u\), the standard deviation \(\sigma_u\) and the endpoint slope \(\dot{\mathbf{x}}_u\). The control signals are normalized along time window by window, the normalized control signals are denoted \(\mathbf{U}'\), and their absolute first-order autocorrelation \(a_u\) and their within-window cross-correlation \(r_u\) with the density trend component \(\mathbf{X}^{(t)}\) are computed from them, where the corrupted channels are excluded from \(r_u\) and the maximum is taken over the intact channels only. These five quantities form the five-dimensional descriptor of that control variable,
\begin{equation}
    \mathbf{q}_u=
    \Big[\mu_u,\ \sigma_u,\ \dot{\mathbf{x}}_u,\ a_u,\ r_u\Big].
    \label{eq:control_q}
\end{equation}
A small MLP turns the descriptor into a learned supplementary score, which is then added to the two interpretable correlation terms to give the score \(s_u\) of the control variable,
\begin{align}
\hat{s}_u
&= \mathrm{MLP}(\mathbf{q}_u), \label{eq:control_shat} \\
s_u
&= r_u+\eta\,a_u+\hat{s}_u, \label{eq:control_s}
\end{align}
where \(\eta=0.25\). The last layer of this MLP is zero-initialized, so at the beginning of training the ranking is decided entirely by the two correlation terms. The \(k\) control variables with the highest scores are kept from the normalized control signals \(\mathbf{U}'\) and their sub-matrix is denoted \(\mathbf{U}_{k}\in\mathbb{R}^{L\times k}\). The selected variables are weighted smoothly by their scores, \(w_u=\mathrm{sig}(\kappa(s_u-\tau))\) with \(\kappa=6\) and \(\tau=0.2\), and during training these weights are dropped out with probability \(0.15\). The weighted control signals are \(\mathbf{U}_{k}\odot\mathbf{w}_{k}\), where \(\mathbf{w}_{k}\) collects the weights of these \(k\) variables, and a bias-free linear layer \(\mathbf{W}_{c}\) then maps them to \(C_c=10\) dimensions, giving the control features \(\mathbf{U}_{c}\in\mathbb{R}^{L\times C_c}\). This representation is then patched like the density branch, embedded into \(d\)-dimensional tokens and scaled uniformly by a learnable gate. These tokens enter only the trend branch and act only as source nodes, Section~\ref{sec:graph}.

\subsection{Fixed Directed Graph and Dual Experts}
\label{sec:graph}

\subsubsection{Fixed Directed-Graph Construction}
\label{sec:graph_def}

\begin{figure*}[!t]
\centering
\includegraphics[width=\textwidth]{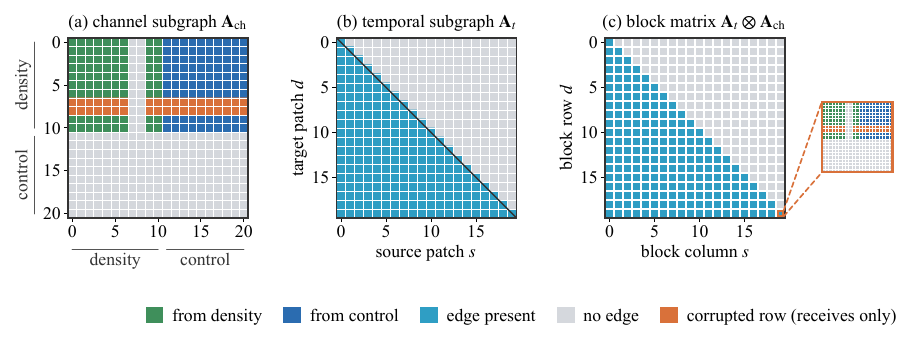}
\caption{The two subgraphs of the trend expert and the block matrix they form, taken from a window of test discharge \#106879, $t=8.00$--$8.50$\,s, whose density channels $D_7$ and $D_8$ are corrupted. (a) Channel subgraph $\mathbf{A}_{\mathrm{ch}}$: row $d$ is a target and column $s$ a source. For a corrupted channel the orange row marks that it receives and the grey column marks that it never sends, grey means that the edge from a source to a target does not exist, and different colours mark different information sources. (b) Temporal subgraph $\mathbf{A}_t$: a patch reads itself and earlier patches only, never later ones. (c) Block matrix $\mathbf{A}_t\otimes\mathbf{A}_{\mathrm{ch}}$, where every filled cell is one copy of (a). The marked cell is expanded into the thumbnail.}
\label{fig:graphs}
\end{figure*}

Information in a corrupted channel would contaminate the intact density channels in reverse, so message passing is unidirectional: only the intact channels serve as information sources and the corrupted channels only receive. Since the corruption mask exists, the graph structure can naturally be built with that mask defining the direction. Fig.~\ref{fig:graphs} draws the full trend-expert matrix of one window together with the two subgraphs.

Following the way Timer-XL~\cite{liu2025timerxl} builds its Transformer mask, we first build a channel subgraph \(\mathbf{A}_{\text{ch}}\) and a temporal subgraph \(\mathbf{A}_{t}\), and take their Kronecker product to obtain the full graph. The former states which channels may exchange information and in which direction, the latter the causal direction. The full trend graph has \(C_{n}=C_e+C_c\) nodes per patch because it also carries the control tokens, the full frequency graph has \(C_{n}=C_e\) and only density tokens. After the Kronecker product the channels of one patch are adjacent and the patches of one channel are \(C_n\) apart.

Columns of \(\mathbf{A}_{\text{ch}}[d,s]\) are sources and rows are targets, with \(1\) for a directed edge from \(s\) to \(d\). For the trend graph this matrix \(\mathbf{A}_{\text{ch}}\) is panel (a) of Fig.~\ref{fig:graphs}, where \(c_e\) and \(c_u\) index a density channel and a control variable respectively. That is, \(\mathbf{A}_{\text{ch}}[c_e,c_e]=m_{c_s}\) between density channels and \(\mathbf{A}_{\text{ch}}[c_e,c_u]=1\) from a control token to a density channel, while every control row is zero, which means that a control node only sends auxiliary information and never absorbs any. A source is allowed only if the density channel is intact, and the whole column of a corrupted density channel is zero, so intact channels keep their self-loops while corrupted channels have neither a self-loop nor an outgoing edge, which blocks the propagation of information from the corrupted density channels. The frequency expert takes no control variables, so its channel subgraph is the upper-left block of panel (a) of Fig.~\ref{fig:graphs}.

The temporal subgraph keeps the causal relation of the past and the present, \(\mathbf{A}_{t}[d,s]=\mathbf{1}[s\le d]\), so the node-level adjacency is exactly \(\mathbf{A}=\mathbf{A}_{t}\otimes\mathbf{A}_{\text{ch}}\). \(\mathbf{A}_{t}\) is lower triangular, which allows information to travel only from the past to the future and never the reverse. The Kronecker product of the two subgraphs therefore fixes both the inter-variable and the temporal relations in one construction. Panels (b) and (c) of Fig.~\ref{fig:graphs} show the temporal subgraph and the full trend graph respectively.

\subsubsection{Dual Graph Experts and Hierarchical Fusion}
\label{sec:experts}

Both experts are built from the same GAT block but have independent parameters.

Before entering the trend graph, a density node concatenates its trend token, trend prior and statistical prior along the last axis, giving \(\mathbb{R}^{T\times C_e\times 3d}\). A control node extracts no prior, so its token is repeated once and padded with a block of zeros to reach the same width, \(\mathbb{R}^{T\times C_c\times 3d}\). Concatenating the two along the channel axis gives \(\mathbb{R}^{T\times(C_e+C_c)\times 3d}\), which one fusion FFN shared by all nodes compresses to \(\mathbf{F}^{(t)}\in\mathbb{R}^{T\times(C_e+C_c)\times d}\).

Every GAT block uses pre-normalization and two residuals. Let \(\mathcal{N}(i)\) be the set of in-neighbours of node \(i\) in the full graph, that is the non-zero columns of row \(i\) of the adjacency matrix, and let \(\mathbf{H}\) be the node features entering one block, which is \(\mathbf{F}^{(t)}\) for the first block. Each layer first normalizes the node features, \(\bar{\mathbf{H}}=\mathrm{LN}(\mathbf{H})\) where \(\mathrm{LN}\) is the layer normalization, and then projects them into queries, keys and values, \(\mathbf{Q}=\mathbf{W}_{l}\bar{\mathbf{H}}\) and \(\mathbf{K}=\mathbf{V}=\mathbf{W}_{r}\bar{\mathbf{H}}\), and the attention weights are a softmax over the in-neighbours,
\begin{align}
\alpha_{ij}
&= \operatorname*{softmax}_{j\in\mathcal{N}(i)}\Big(\mathbf{a}^{\top}\mathrm{LeakyReLU}(\mathbf{Q}_i+\mathbf{K}_j)\Big),
\label{eq:attn_alpha} \\
\mathbf{h}'_i
&= \mathbf{h}_i+
\mathrm{Dropout}\!\Big(
\sum_{j\in\mathcal{N}(i)}\alpha_{ij}\mathbf{V}_j
\Big),
\label{eq:attn_h}
\end{align}
where \(\mathbf{a}\) is a learnable score vector per attention head, the heads are computed independently and concatenated, and \(\alpha_{ij}\) depends on the sample and the layer. A second residual branch \(\mathbf{h}''_i=\mathbf{h}'_i+\mathrm{FFN}(\mathrm{LN}(\mathbf{h}'_i))\) follows, that is, normalize, pass through the FFN and add the residual back. Since \(\mathcal{N}(i)\) is fully given by the graph, whatever the weights, a corrupted density channel never sends information. After these layers the trend expert keeps only the density nodes as output, \(\mathbf{H}^{(t)}\in\mathbb{R}^{T\times C_e\times d}\), and the control nodes take part only as sources.

The frequency expert has the same network structure as the trend expert but no control nodes in its graph. Its frequency token is first conditioned on the output of the trend branch, then concatenated with the frequency prior and the statistical prior along the last axis and sent to the graph expert through the fusion FFN. Afterwards, the expert output is residually fused with the input to the expert, giving the frequency-branch output \(\mathbf{H}^{(f)}\).

The two branch outputs are fused, \(\mathbf{H}=\mathbf{H}^{(t)}+\mathrm{sig}(\beta)(\mathbf{H}^{(f)}-\mathbf{H}^{(t)})\), where \(\mathbf{H}^{(t)}\) and \(\mathbf{H}^{(f)}\) are the outputs of the trend expert and of the frequency branch, which share the same shape, \(\mathrm{sig}(\beta)\) is the gate weight, and the learnable scalar \(\beta\) is initialized at \(-2.5\). The density signal rises, plateaus and falls with the discharge and is dominated by the trend, while the frequency component only adds superimposed detail, so the frequency branch corrects the trend only mildly.
Then the fused representation \(\mathbf{H}\in\mathbb{R}^{T\times C_e\times d}\) is projected to \(\mathbf{R}\in\mathbb{R}^{L\times C_e}\), a correction to the preliminary imputation \(\tilde{\mathbf{X}}\). \(\mathbf{R}\) corrects only the corrupted density channels of \(\tilde{\mathbf{X}}\), as
\begin{equation}
    \mathbf{X}_0=\mathbf{m}^{\top}\odot\mathbf{X}
    +(\mathbf{1}-\mathbf{m})^{\top}\odot
    \big(\tilde{\mathbf{X}}+\mathbf{R}\big),
    \label{eq:hard_constraint}
\end{equation}
after which the initial reconstruction \(\mathbf{X}_0\) is obtained.

\subsection{Bridge Refinement}
\label{sec:decode}
After the preceding modules the initial reconstruction \(\mathbf{X}_0\) is obtained, and a linear interpolation is built on \(\mathbf{X}_0\),
\begin{equation}
\mathbf{X}_{\sigma}
= r\mathbf{X}_0+(1-r)\mathbf{X}
+\sigma\sqrt{1-r}\,\boldsymbol{\epsilon},
\qquad
r
= \frac{\sigma^{2}}{\sigma_{\max}^{2}}.
\label{eq:interpolant}
\end{equation}
where \(\boldsymbol{\epsilon}\) is Gaussian noise and \(\sigma\) is uniform on \([0.002,1.0]\). At \(\sigma=\sigma_{\max}\) the state returns to the endpoint \(\mathbf{X}_0\) and at \(\sigma=0\) to the target \(\mathbf{X}\). The interpolated state \(\mathbf{X}_{\sigma}\), \(\sigma\) and \(\mathbf{H}\) are then mapped to a common dimension and fed to the RefineNet \(R_\Theta\), a simple module built from two one-dimensional convolutions, which outputs the denoised prediction \(\hat{\mathbf{Y}}\).

\begin{figure}[!t]
\centering
\includegraphics[width=\linewidth]{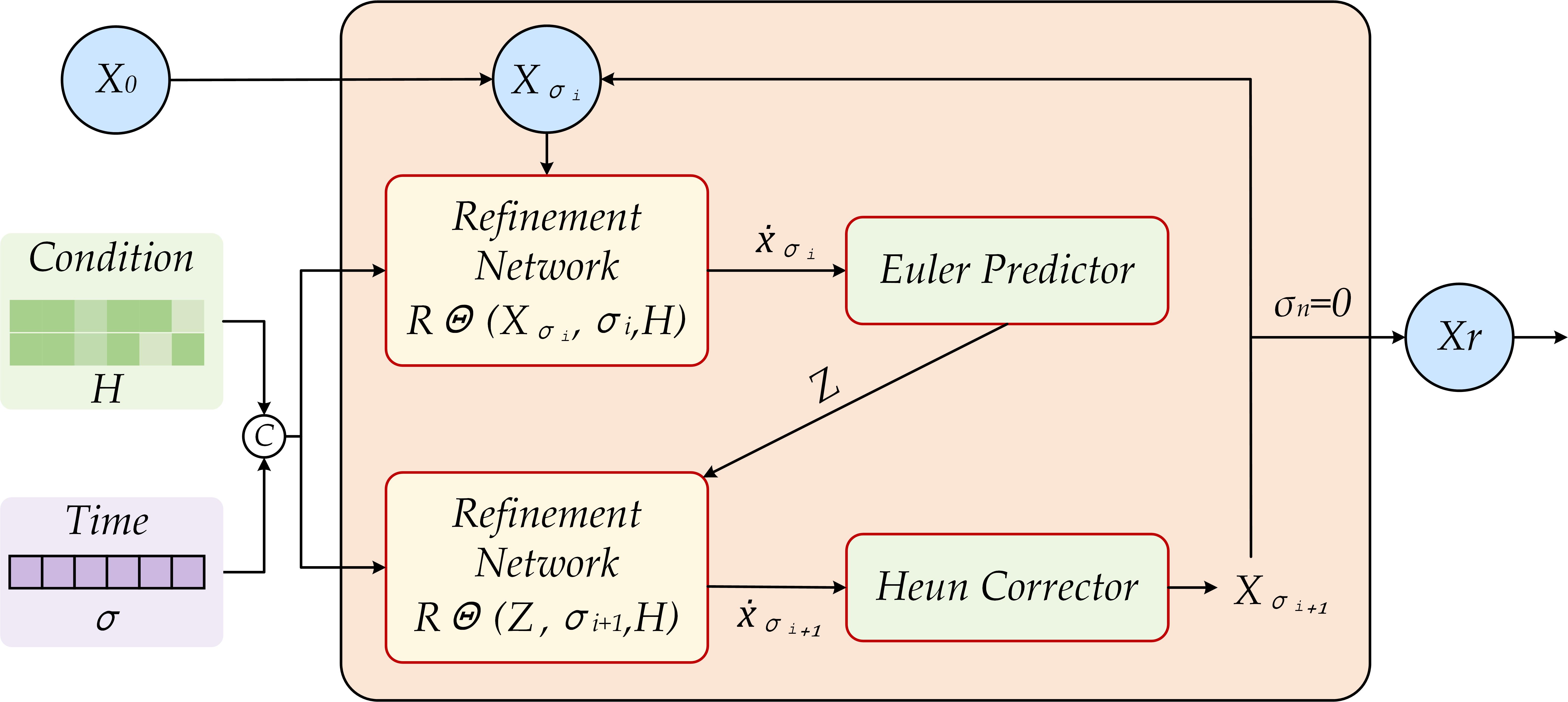}
\caption{Inference process of the bridge refinement.}
\label{fig:bridge}
\end{figure}

At inference the integration starts from \(\mathbf{X}_0\) along the bridge ODE,
\begin{equation}
    \mathcal{K}=
    -\sigma\left(
    \frac{\dot{\mathbf{X}}_{\sigma_i}-\mathbf{X}_{\sigma}}{\sigma^{2}}
    -\frac{\mathbf{X}_0-\mathbf{X}_{\sigma}}{\sigma_{\max}^{2}-\sigma^{2}}
    \right),
    \label{eq:ode}
\end{equation}
\(\mathcal{K}\) is determined by four elements: the current state \(\mathbf{X}_{\sigma}\), the output \(\dot{\mathbf{X}}_{\sigma_i}\) of \(R_\Theta\) at that state, the current noise level \(\sigma\) and the initial reconstruction \(\mathbf{X}_0\). The first term pulls the state to the current estimate and the second one to the endpoint \(\mathbf{X}_0\), the second dominating near \(\sigma_{\max}\) so that the path starts there. Sampling runs from \(\sigma_{\max}\) down to \(0\) in \(N=8\) steps, and the step size at step \(i\) is \(\Delta\sigma_i=\sigma_{i+1}-\sigma_i\). Each step calls \(R_\Theta\) twice for denoising refinement.
The first call of \(R_\Theta\) at \((\mathbf{X}_{\sigma_i},\sigma_i)\) gives \(\dot{\mathbf{X}}_{\sigma_i}\) and the Euler predictor computes
\begin{equation}
\mathbf{k}_1=\mathcal{K}(\mathbf{X}_{\sigma_i},\dot{\mathbf{X}}_{\sigma_i},\sigma_i,\mathbf{X}_0),\qquad
\mathbf{Z}=\mathbf{X}_{\sigma_i}+\Delta\sigma_i\mathbf{k}_1,
\end{equation}
the second call at \((\mathbf{Z},\sigma_{i+1})\) gives \(\dot{\mathbf{X}}_{\sigma_{i+1}}\) and the Heun corrector computes
\begin{equation}
\begin{aligned}
\mathbf{k}_2 &= \mathcal{K}(\mathbf{Z},\dot{\mathbf{X}}_{\sigma_{i+1}},\sigma_{i+1},\mathbf{X}_0),\\
\mathbf{X}_{\sigma_{i+1}} &= \mathbf{X}_{\sigma_i}+\frac{\Delta\sigma_i}{2}(\mathbf{k}_1+\mathbf{k}_2).
\end{aligned}
\label{eq:heun}
\end{equation}
At \(\sigma=0\) the level can no longer be advanced, so the last step keeps the Euler prediction only. The intact channels are reset to their observations after every step, and the final state is the output \(\hat{\mathbf{X}}\). The inference process of the bridge refinement is shown in Fig.~\ref{fig:bridge}.

\subsection{Loss Function}
\label{sec:loss}

All parts are trained jointly by one objective that couples the initial reconstruction with the bridge loss of the denoised output, both on the corrupted positions,
\begin{equation}
    \mathcal{L}=
    \frac{1}{|\Omega|}\sum_{(t,c)\in\Omega}
    \Big[
    \big(X_{t,c}^{(0)}-X_{t,c}\big)^{2}
    +\lambda\big(\hat{\mathbf{Y}}_{t,c}-X_{t,c}\big)^{2}
    \Big],
    \label{eq:total_loss}
\end{equation}
where \(\Omega=\{(t,c):m_c=0\}\), \(X_{t,c}^{(0)}\) is the initial reconstruction, \(\hat{\mathbf{Y}}_{t,c}\) the denoised estimate, \(X_{t,c}\) the ground truth and \(\lambda=1.0\). Both terms are normalized by \(|\Omega|\), so windows with different numbers of corrupted channels contribute comparably while intact positions are never supervised.

\section{Experiments} 
This section evaluates the model from four dimensions. First, it compares the model with recent time-series models on the same dataset and under the same corruption protocol, and examines how the recovery performance of different models degrades as more channels are lost. Second, it conducts ablation experiments on the components of MDG-Net, namely the trend expert, the frequency expert, the three priors, the control path, and the bridge refinement. Third, it examines the behavior of the directed masked graph against a fully connected graph and a KNN graph, as well as the behavior of graph attention against masked attention under the same directed structure. Finally, it studies the sensitivity of the model to the number of retained control variables \(k\) and the number of bridge steps.

\subsection{Datasets and Evaluation Metric} 

We introduce EP-593, a plasma discharge dataset built from 593 real discharges on EAST. EP-593 contains the density signals acquired by the 11 POINT channels, together with the 40 control variables recorded in EAST experiments. The 40 control variables include Pro\_inject, SMBI, and heat\_ECRH, and their physical meanings and units are listed in Table~\ref{tab:control}. We split the dataset by shot into 413 training shots, 60 validation shots, and 120 test shots. In the experiments, the data of each shot are divided into windows of 500 time steps, each serving as a sample, and each sample covers the 11 line-integrated density channels and is accompanied by 40 synchronized engineering control signals. The density signals are sampled at 1\,kHz, so one window corresponds to 0.5\,s of the discharge. Because the sampling rates of the control signals are not identical, we take the density signal as the reference and resample each control signal so that its time stamps are aligned sample by sample with those of the density signal.

To keep the labels as correct real data, we do not use genuinely corrupted data. Instead, we simulate the corruption by randomly setting the whole time series of a complete channel of the intact real signal to zero. Concretely, for each discharge $1$ to $3$ channels are drawn with a fixed seed and their entire time series is set to zero. In addition, because the magnitudes of the control variables differ considerably, we standardise all of them. The standardisation statistics are computed on the training split only and kept unchanged for validation and test, and the model output is de-standardised afterwards.

Predictions and targets are first restored with the per-channel standard deviation computed on the training split, and MSE and MAE are then computed on the corrupted channels, namely the metrics reported in all tables below. A lower value means a better fit.

\begin{table}[!t]
\centering
\caption{Physical meanings and adopted units of the 40 control signals.}
\label{tab:control}
\resizebox{\linewidth}{!}{%
\begin{tabular}{llc}
\toprule
Signal & Physical meaning & unit \\ \midrule
Pro\_inject & Pellet Injection System & V \\
SMBI[0--2] & Supersonic Molecular Beam Injection System & V \\
heat\_ECRH[0--3]& Electron Cyclotron Resonance Heating System & V \\
coil\_cur[1/2] & Poloidal field coil current & A \\
heat\_ICRF[0--15] & Ion Cyclotron Resonance Heating System & V \\
heati2\_LHW & 2.45 GHz LHW Current Drive and Heating System & KW \\
heati4\_LHW & 4.6 GHz LHW Current Drive and Heating System & KW \\
heatr2\_LHW & 2.45 GHz LHW Current Drive and Heating System & KW \\
heatr4\_LHW & 4.6 GHz LHW Current Drive and Heating System & KW \\
heatlhv\_NBI1/2 & NBI left-source beam acceleration voltage & V \\
heatlhi\_NBI1/2 & NBI left-source beam current & A \\
heatrhv\_NBI1/2 & NBI right-source beam acceleration voltage & V \\
heatrhi\_NBI1/2 & NBI right-source beam current & A \\
vkhpev1 & Gas puffing signal & V \\
vldl1 & Lithium / boron powder injection signal & V \\
\bottomrule
\end{tabular}}
\end{table}

\begin{figure*}[!t]
\centering
\includegraphics[width=\textwidth]{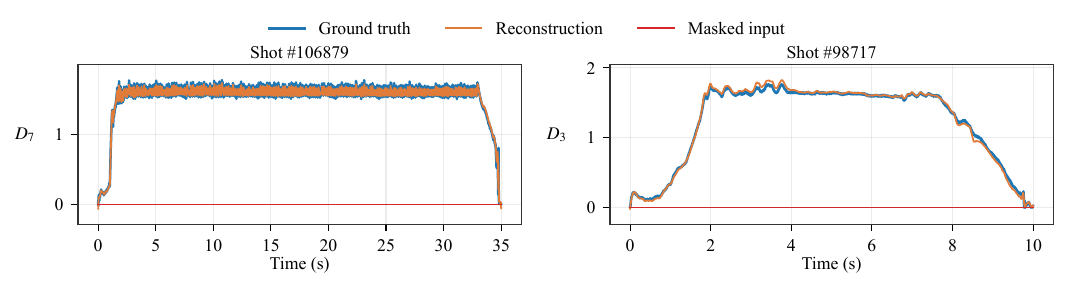}
\caption{Recovery of one corrupted channel in each of three different shots, from strong to weak oscillation: \#106879 ($D_7$), \#133005 ($D_5$) and \#98717 ($D_3$). The blue curve is the ground truth, the orange curve is the reconstruction of the proposed model, and the flat red line is the input the model receives, in which that channel is set to zero. The horizontal axis is time in seconds and every panel spans the whole discharge.}
\label{fig:recovery}
\end{figure*}

\subsection{Implementation Details} 
MDG-Net is implemented in PyTorch 2.3 with PyTorch Geometric and trained on a single NVIDIA RTX 4090 GPU. The window length is $L=500$ and the patch length is $P=25$, so each branch has $T=20$ patches. The hidden dimension is $d=128$, the feed-forward width is $256$ and the number of attention heads in the GAT is $4$. The trend expert stacks three GAT modules and the frequency expert only one, and the dropout is $0.1$ throughout the model. The control signals are compressed into $C_c=10$ control features, and the top-$k$ selection keeps $k=8$ of the $40$ variables. The trend prior uses a depth-wise kernel of length $7$, and the temporal decomposition uses a moving average of window $25$. The bridge model uses $N=8$ integration steps at inference with $\sigma_{\min}=0.002$ and $\sigma_{\max}=1.0$, and the weight of the bridge loss is $\lambda=1.0$.

Training uses AdamW with a learning rate of $10^{-4}$, weight decay $10^{-4}$, cosine decay, gradient clipping at $1.0$ and a batch size of $16$, for at most $10$ epochs with an early-stopping patience of $5$. All compared methods are retrained on the same splits under the same corruption protocol, and the metrics are computed with the same evaluation code.

Fig.~\ref{fig:recovery} gives the output of the model on individual discharges and shows, for three discharges whose oscillation strength differs, how the corrupted channel of each is recovered, so that the reconstruction quality of the model can be judged over several oscillation strengths.

\subsection{Comparison with Recent Models}
\label{sec:comparison}
This section compares the recovery of the proposed model with that of recent time-series models. Every model is compared both when one to three corrupted density channels are drawn at random and when the number of corrupted density channels is increased gradually.

\begin{table}[!t]
\centering
\caption{Comparison of recovery performance with baseline models. \textbf{Bold} denotes the best result among the ten methods, and \underline{underline} denotes the second best}
\label{tab:comparison}
\footnotesize
\setlength{\tabcolsep}{2pt}
\resizebox{\ifdim\width>\columnwidth \columnwidth\else\width\fi}{!}{%
\begin{tabular}{ccccccc}
\toprule
\textbf{No.} & \textbf{Algorithm} & \textbf{Publish} & \textbf{Backbone} & \textbf{MSE} & \textbf{MAE} & \textbf{Code} \\ \midrule
01 & TimeMixer~\cite{wang2024timemixer}      & ICLR 2024  & MLP         & 0.0376 & 0.1100 & \href{https://github.com/kwuking/TimeMixer}{URL} \\
02 & TimeCIB~\cite{choi2024conditional}        & ICLR 2024  & RNN         & 0.0190 & 0.0873 & \href{https://github.com/Chemgyu/TimeCIB}{URL} \\
03 & HDMixer~\cite{HDMixer}        & AAAI 2024  & MLP         & 0.0458 & 0.1054 & \href{https://github.com/hqh0728/HDMixer}{URL} \\
04 & CrossLinear~\cite{CrossLinear}    & KDD 2025   & MLP         & 0.0489 & 0.1423 & \href{https://github.com/mumiao2000/CrossLinear}{URL} \\
05 & Timer-XL~\cite{liu2025timerxl}       & ICLR 2025  & Transformer & 0.0196 & 0.0685 & \href{https://github.com/thuml/Timer-XL}{URL} \\
06 & DUET~\cite{qiu2025duet}           & KDD 2025   & MLP         & 0.0673 & 0.1516 & \href{https://github.com/decisionintelligence/DUET}{URL} \\
07 & XLinear~\cite{chen2026xlinear}        & AAAI 2026  & MLP         & 0.0264 & 0.1015 & \href{https://github.com/Zaiwen/XLinear}{URL} \\
08 & TeCh~\cite{TeCh}           & ICLR 2026  & Transformer & \underline{0.0134} & \underline{0.0570} & \href{https://github.com/Levi-Ackman/TeCh}{URL} \\
09 & SeesawNet~\cite{seesawnet2026}      & IJCAI 2026 & Transformer & 0.0276 & 0.1201 & \href{https://github.com/dreamone-Lee/SeesawNet}{URL} \\
10 & MDG-Net (Ours) &            & GNN         & \textbf{0.0102} & \textbf{0.0496} & \href{https://github.com/Event-AHU/OpenFusion}{URL} \\
\bottomrule
\end{tabular}%
}
\end{table}

\begin{figure*}[!t]
\centering
\includegraphics[width=\textwidth]{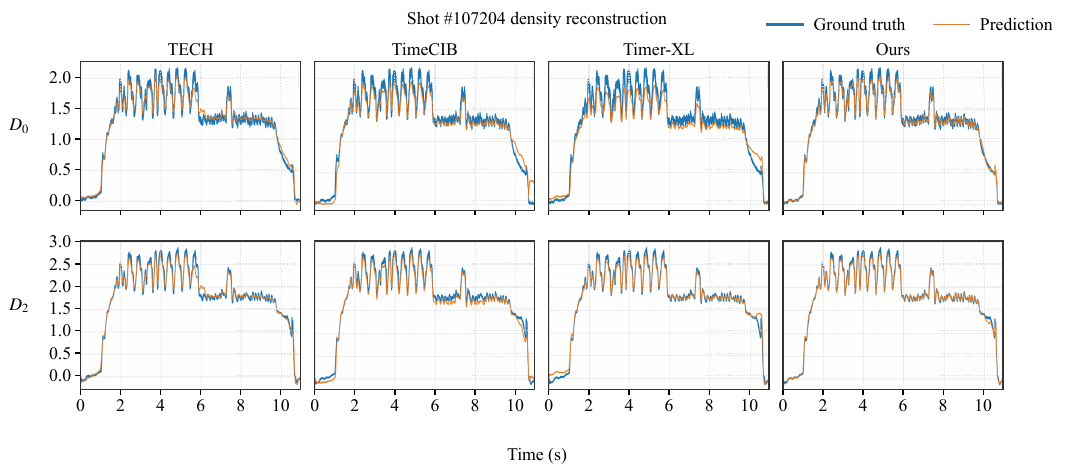}
\caption{Visualization of the recovery of the corrupted channels $D_0$ and $D_2$ of discharge \#107204 by the different models. The columns are, in order, TeCh, TimeCIB, Timer-XL and the proposed model. The blue curve is the ground truth and the orange curve is the prediction of the model of that column. The panels of a row share the same vertical scale and the horizontal axis is time in seconds.}
\label{fig:recovery-compare}
\end{figure*}

The compared models in Table~\ref{tab:comparison} are all multi-channel mixing time-series models. Their inputs are the same as ours, namely the density channels with random zeros together with the control variables, $51$ variables in total, and the window length, the batch size and the learning rate are set identically. The proposed MDG-Net attains the lowest error on both metrics, $0.0102$ in MSE and $0.0496$ in MAE. Grouped by backbone, the strongest Transformer-based method is TeCh at $0.0134$ and $0.0570$, still about $31\%$ and $15\%$ above ours respectively. The other Transformer-based methods are Timer-XL at $0.0196$ and $0.0685$ and SeesawNet, which is worse at $0.0276$ and $0.1201$, and the RNN-based TimeCIB reaches $0.0190$ and $0.0873$. The MLP-based methods are all further behind. XLinear is the best of them at $0.0264$ and $0.1015$, followed by TimeMixer at $0.0376$ and $0.1100$, HDMixer at $0.0458$ and $0.1054$ and CrossLinear at $0.0489$ and $0.1423$, while DUET is the worst on both metrics at $0.0673$ and $0.1516$, which is about $6.6$ times our MSE and $3.1$ times our MAE.

The corruption here removes a whole channel over the whole window, so the missing values cannot be extrapolated from their own history and the only available evidence is the other channels, their earlier values and the control signals. Methods that mix channels at every time step yet lack an explicit directed structure, such as the MLP and the channel-token models, must learn from the data when a channel can be trusted. The fixed graph states this directly in its adjacency matrix. Moreover the control variables carry a large amount of noise, and we set a control-variable compression module against that noise to filter it out and extract the useful information. Therefore on this real multivariate dataset with noisy information, our model recovers the corrupted variables better than the other models.

For a more direct comparison we visualise the recovery of the above models on discharge \#107204 (corrupted channels $D_0$ and $D_2$) in Fig.~\ref{fig:recovery-compare}, where every model occupies its own panel. All three compared methods reproduce the overall trend and the plateau level of the discharge, and the differences show up mainly in the details: on channel $D_0$ the predictions of all three are biased low, whereas the prediction of the proposed model stays closer to the ground truth. At the rapid collapse at the end of the discharge all three deviate noticeably (undershooting through the zero line or arriving too late), while the proposed model keeps tracking the ground truth even at the very end.

\begin{table*}[!t]
\centering
\caption{Comparison of recovery error as a function of the number of corrupted channels. \textbf{Bold} marks the best result in each column, and \underline{underline} marks the second best.}
\label{tab:missing}
\resizebox{0.95\textwidth}{!}{%
\begin{tabular}{l*{12}{c}}
\toprule
\multirow{2}{*}{Algorithm} & \multicolumn{2}{c}{\makecell{missing\\3}} & \multicolumn{2}{c}{\makecell{missing\\4}} & \multicolumn{2}{c}{\makecell{missing\\5}} & \multicolumn{2}{c}{\makecell{missing\\6}} & \multicolumn{2}{c}{\makecell{missing\\7}} & \multicolumn{2}{c}{\makecell{missing\\8}} \\
\cmidrule(lr){2-3}\cmidrule(lr){4-5}\cmidrule(lr){6-7}\cmidrule(lr){8-9}\cmidrule(lr){10-11}\cmidrule(lr){12-13}
 & MSE & MAE & MSE & MAE & MSE & MAE & MSE & MAE & MSE & MAE & MSE & MAE \\ \midrule
TimeMixer   & 0.0322 & 0.1037 & 0.0579 & 0.1271 & 0.0867 & 0.1817 & 0.1584 & 0.3210 & 0.2168 & 0.3656 & 0.3832 & 0.4836 \\
TimeCIB     & 0.0240 & 0.0870 & 0.0267 & 0.1019 & 0.0316 & 0.1088 & 0.0446 & 0.1353 & 0.0806 & 0.1918 & 0.1195 & 0.2277 \\
HDMixer     & 0.0530 & 0.1180 & 0.0642 & 0.1397 & 0.0995 & 0.1738 & 0.1481 & 0.2255 & 0.2450 & 0.2885 & 0.2762 & 0.3147 \\
CrossLinear & 0.0478 & 0.1397 & 0.0781 & 0.1839 & 0.1282 & 0.2197 & 0.2586 & 0.3910 & 0.3444 & 0.4472 & 0.4922 & 0.5156 \\
Timer-XL    & 0.0339 & 0.0674 & 0.0515 & 0.0907 & 0.0995 & 0.1846 & 0.1971 & 0.2846 & 0.4467 & 0.4974 & 0.8700 & 0.7511 \\
DUET        & 0.0643 & 0.1533 & 0.0748 & 0.1721 & 0.1132 & 0.2286 & 0.1943 & 0.3229 & 0.2942 & 0.4093 & 0.4481 & 0.5232 \\
XLinear     & 0.0300 & 0.1012 & 0.0366 & 0.1241 & 0.0501 & 0.1468 & 0.0582 & 0.1603 & 0.0820 & 0.2114 & 0.1725 & 0.3392 \\
TeCh        & \underline{0.0155} & \underline{0.0568} & \underline{0.0177} & \underline{0.0616} & \textbf{0.0174} & \textbf{0.0583} & \underline{0.0337} & \underline{0.0631} & \textbf{0.0232} & \textbf{0.0709} & \textbf{0.0233} & \underline{0.0806} \\
SeesawNet   & 0.0269 & 0.1147 & 0.0332 & 0.1258 & 0.0366 & 0.1201 & 0.0580 & 0.1518 & 0.1056 & 0.2185 & 0.1593 & 0.2659 \\
MDG-Net (Ours) & \textbf{0.0117} & \textbf{0.0498} & \textbf{0.0146} & \textbf{0.0551} & \underline{0.0204} & \underline{0.0592} & \textbf{0.0155} & \textbf{0.0564} & \underline{0.0239} & \underline{0.0715} & \underline{0.0256} & \textbf{0.0778} \\
\bottomrule
\end{tabular}%
}
\end{table*}

\emph{Comparison under different numbers of corrupted channels.} Table~\ref{tab:missing} increases the number of corrupted channels from $3$ to $8$ step by step, infers with the weights of the models in Table~\ref{tab:comparison} and reports the error of every compared method at each missing count. The MSE of the proposed model grows from $0.0117$ at three channels to $0.0256$ at eight, and its MAE from $0.0498$ to $0.0778$, so when $8$ of the $11$ channels are lost the error is still only $2.2$ times the three-channel value and the MAE is $56\%$ higher. The model degrades gradually rather than collapsing, and at that point the three remaining intact channels together with the control signals are still enough to place the overall shape of the waveform. Each missing count is increased step by step, but the corrupted-channel set of a later count is not obtained by adding to the set of the previous one, it is generated independently, so individual entries of the same model need not be strictly monotone.

Compared count by count, MDG-Net and TeCh are always the two best methods, and for the other eight methods the MSE is above $0.08$ and the MAE above $0.19$ once the missing count reaches $7$. At $m=3$ the MSE of our model is $0.0117$ and that of TeCh is $0.0155$, so ours is $25\%$ lower. At $m=4$ ours is $0.0146$ and that of TeCh is $0.0177$, so ours is $18\%$ lower. At $m=6$ TeCh rises to $0.0337$ while ours is $0.0155$, so ours is $54\%$ lower. At $m=5$, $7$ and $8$ the MSE of TeCh is slightly lower than ours. At $m=5$ TeCh is $0.0174$ and ours is $0.0204$, at $m=7$ TeCh is $0.0232$ and ours is $0.0239$, and at $m=8$ TeCh is $0.0233$ and ours is $0.0256$. The gap between the two is much smaller than the gap that separates them from the third method, and at $m=8$ the third method TimeCIB reaches $0.1195$ in MSE, which is $4.7$ times ours.

In terms of the growth factor, the MSE of MDG-Net and of TeCh only rises by a factor of $2.2$ and $1.5$ from $m=3$ to $m=8$, while the other eight methods rise by a factor between $5.0$ and $25.7$. Timer-XL degrades most, with MSE rising from $0.0339$ to $0.8700$ ($25.7$ times), and the factors of TimeMixer and CrossLinear are $11.9$ and $10.3$. The masked directed graph of MDG-Net means that a growing number of corrupted channels only reduces the sources of information and does not increase the wrong information. As the number of corrupted channels grows, a channel-mixing method that does not specify the direction of information flow explicitly suffers from more wrong information while its correct information decreases, so its error accumulates quickly.

\subsection{Ablation Study}
\begin{table}[!t]
\centering
\caption{Component ablation. TEM, FEM, PRM, CSP and BRM denote the trend expert module, the frequency expert module, the prior modules, the control signal path and the bridge refinement module, respectively. }
\label{tab:ablation}
\resizebox{\columnwidth}{!}{%
\begin{tabular}{cccccccc}
\toprule
 &TEM& FEM& PRM& CSP& BRM& MSE & MAE\\
\midrule
\#1 & \cmark& \cmark & \cmark & \cmark & \cmark & \textbf{0.0102}&\textbf{0.0496}\\
\#2 & \xmark& \cmark & \cmark & \cmark & \cmark & 0.0237&0.0748\\
\#3 & \cmark& \xmark & \cmark & \cmark & \cmark & \underline{0.0125}&\underline{0.0519}\\
\#4 & \cmark& \cmark & \xmark & \cmark & \cmark & 0.0156&0.0536\\
\#5 & \cmark& \cmark & \cmark & \xmark & \cmark & 0.0160&0.0615\\
\#6 & \cmark& \cmark & \cmark & \cmark & \xmark & 0.0191&0.0645\\
\bottomrule
\end{tabular}}
\end{table}
\emph{Component analysis.} Table~\ref{tab:ablation} shows that removing the trend expert causes the largest degradation: MSE rises from $0.0102$ to $0.0237$ and MAE from $0.0496$ to $0.0748$, more than doubling the squared error. This is expected, because the dominant pattern of the density signal itself is the trend, and the trend expert is also designed as the backbone expert in our model MDG-Net. Removing the bridge module is the second most serious change, with MSE rising to $0.0191$ and MAE to $0.0645$, which shows that recovering every patch with the two graph experts alone is not enough and that the bridge refinement accounts for a considerable part of the final accuracy. Dropping the control path raises MSE from $0.0102$ to $0.0160$, an increase of $57\%$, and MAE from $0.0496$ to $0.0615$, an increase of $24\%$. This shows that the model does learn the correlation between the control variables and the density correctly, and that it uses the control information effectively after removing the noise in it. Dropping the three priors raises MSE from $0.0102$ to $0.0156$, an increase of $53\%$, and MAE from $0.0496$ to $0.0536$, an increase of $8\%$. This shows that extracting the priors from the whole window first and injecting them into a single token as global guidance is effective. The frequency expert contributes least, since removing it only raises MSE from $0.0102$ to $0.0125$, a smaller degradation than that of any other module. This is consistent with its design, because it is only responsible for supplying high-frequency detail, so it is expected that the metrics do not degrade much when it is removed.

\begin{table}[!t]
\centering
\caption{Comparison of the ways of constructing the inter-channel graph, together with the comparison against the masked transformer.}
\label{tab:graph_struct}
\begin{tabular}{ccc}
\toprule
Graph structure & MSE & MAE \\ \midrule
Fully connected graph & \underline{0.0125} & 0.0522 \\
KNN graph & 0.0176 & \textbf{0.0487} \\
Masked Transformer & 0.0133 & 0.0561 \\
MDG-Net(Ours) & \textbf{0.0102} & \underline{0.0496} \\
\bottomrule
\end{tabular}

\end{table}

\emph{Role of the directed graph structure.} Table~\ref{tab:graph_struct} compares MDG-Net with different ways of constructing the inter-channel graph and also with the masked transformer. A fully connected graph allows any two channels to exchange information, and a KNN graph re-wires the edges by the similarity inside the window, where $K_{\text{knn}}$ is set to $3$. Neither of them applies a mask, so the estimate of a corrupted channel can flow back into the intact channels. Relative to the proposed method the MSE of the fully connected graph rises from $0.0102$ to $0.0125$, an increase of $23\%$, and that of the KNN graph to $0.0176$, an increase of $73\%$. On MAE the fully connected graph rises from $0.0496$ to $0.0522$, an increase of $5\%$, while the KNN graph falls to $0.0487$, a decrease of $2\%$. The MAE of the KNN graph is therefore slightly better, but its MSE is clearly worse, which shows that its error is concentrated on a few positions with large deviations. This indicates that explicitly restricting the information leaving the corrupted channels has a clear effect on the reconstruction accuracy. The masked transformer replaces the GAT of the model with masked multi-head attention. Both methods forbid a corrupted channel to act as a source, and the weights are learned by the respective attention mechanism. The masked transformer is worse than GAT on both MSE and MAE, which shows that under the same structural constraint the graph message-passing parameterisation of GAT makes better use of these directed structural priors.
\begin{figure*}[!t]
\centering
\includegraphics[width=\textwidth]{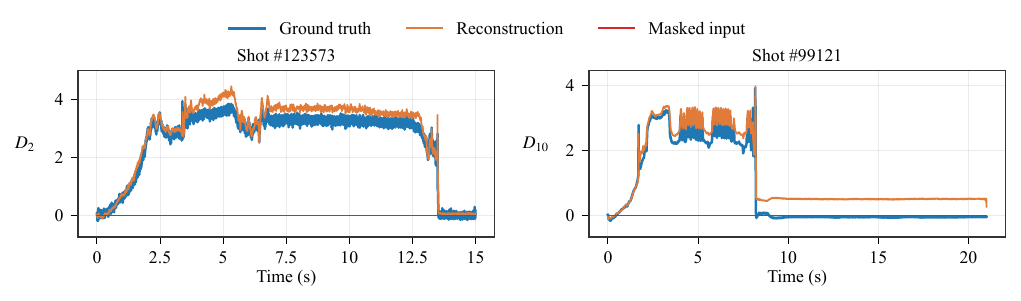}
\caption{Two channels that are harder to recover. The $D_2$ channel of discharge 123573 sits above the ground truth over the plateau and its steps are amplified into spikes. The $D_{10}$ channel of discharge 99121 has its troughs lifted and its oscillation flattened in the sawtooth segment, spikes at the collapse, and then stays at a small positive value while the ground truth has returned to zero. The blue curve is the ground truth, the orange curve is the reconstruction, and the flat red line is the input the model receives.}
\label{fig:hard}
\end{figure*}
\subsection{Parameter Analysis}

\begin{table}[!t]
\centering
\caption{Number of bridge integration steps at inference.}
\label{tab:steps}
\begin{tabular}{ccc}
\toprule
Sampling Steps & MSE & MAE \\ \midrule
1 & \textbf{0.0082} & 0.0499 \\
4 & 0.0112 & 0.0547 \\
8 & \underline{0.0102} & \underline{0.0496} \\
16 & 0.0103 & \textbf{0.0492} \\
\bottomrule
\end{tabular}

\end{table}

\emph{Analysis of sampling steps in the bridge model.} One integration step already reaches an MSE of $0.0082$ (Table~\ref{tab:steps}), and further steps do not improve it monotonically: at $1$, $4$, $8$ and $16$ steps the errors are $0.0082$, $0.0112$, $0.0102$ and $0.0103$, while MAE moves between $0.0492$ and $0.0547$ without a clear trend. Going to $4$ steps degrades the result, going to $8$ steps improves it noticeably, and going to $16$ steps doubles the inference cost while the accuracy barely changes.

\begin{table}[!t]
\centering
\caption{Number of retained control variables.}
\label{tab:topk}
\begin{tabular}{ccc}
\toprule
Top K & MSE & MAE \\ \midrule
4 & 0.0146 & 0.0516 \\
8 & \underline{0.0102} & 0.0496 \\
16 & 0.0103 & \textbf{0.0469} \\
32 & 0.0105 & 0.0485 \\
40 & \textbf{0.0098} & \underline{0.0474} \\
\bottomrule
\end{tabular}

\end{table}

\emph{Controlled-variable analysis of TopK.} The number of retained control variables (Table~\ref{tab:topk}) is a mild knob. With $k=4$, $8$ and $40$ the corrupted-scope MSE stays between $0.0098$ and $0.0146$ and MAE between $0.0469$ and $0.0516$, so all three settings fall inside a narrow band and the result does not depend on a careful choice of $k$. The choice of $k$ mainly means that fewer control variables can supply the information needed to recover the corrupted density channels at the same accuracy, rather than feeding all the many control variables into the graph. We use $k=8$, one fifth of the $40$ variables, in all main experiments.

\subsection{Limitation Analysis} 

Three limitations are worth stating. First, the corruption is produced by zeroing whole channels ourselves. We do have records of genuinely damaged channels, but once a channel has actually failed there is no way to know what value it would have carried had it been healthy, so no reference is available and the recovery accuracy on such real faults cannot be assessed quantitatively. We therefore construct the corruption by blanking intact channels over their whole time span, which preserves the ground truth, and randomise the number and the position of the corrupted channels so that the model has seen one to three channels lost at once in various combinations. Moreover, our model does not have the ability to identify the corrupted density channels automatically. Second, when the fluctuation is too violent or the regime changes strongly, the recovery tends to be offset or over-smoothed, as the two channels in Fig.~\ref{fig:hard} illustrate. Third, no physical constraint is imposed on the output: the model is trained purely on the observed signals and does not enforce consistency with equilibrium reconstruction or with the line-integral geometry of the diagnostic, which leaves room for predictions that fit the waveform but violate the physics. The $D_{10}$ channel of discharge 99121 in Fig.~\ref{fig:hard} is one example: once the flattop has come down the plasma has disappeared and the line-integrated density should physically return to near zero, whereas the prediction stays at $0.50$ until the end of the discharge, because nothing pulls the output back to a physically admissible value.

\section{Conclusion} 
We present MDG-Net, a corrupted-variable recovery network that jointly models the recovery of the tokamak electron density from the temporal and variable dimensions. The framework integrates a channel-aware imputation module that fills a corrupted channel with a weighted average of the intact channels. The imputed sequence is then decomposed into a trend and a frequency component, which are modelled by their own graph-attention experts over a fixed directed graph built from the mask matrix, where the trend branch carries the backbone and the frequency branch only applies an auxiliary correction. In addition we introduce trend, frequency and statistical priors that compress the shape, the spectrum and the statistics of the whole window into a vector injected at the nodes of the corrupted channels, and we design a control-signal compression module that projects effective control tokens out of the many noisy control variables, which take part in message passing over the trend graph as source nodes only. Finally, the fused representation gives the initial recovery, which is refined by the bridge module to produce the final output. These mechanisms collectively make MDG-Net better than the other recent time-series models compared on the recovery accuracy of the corrupted channels. The one-way graph structure guarantees that the information of a corrupted channel never flows back into an intact channel, so that the degradation stays mild when many channels are missing. In addition, we build EP-593 from the real discharge data of EAST as a benchmark dataset for the electron density recovery task.

\small{ 
\bibliographystyle{IEEEtran}
\bibliography{reference}

@misc{si2026hgtsformerhierarchicalhypergraphtransformer,
      title={HGTS-Former: Hierarchical HyperGraph Transformer for Multivariate Time Series Analysis}, 
      author={Hao Si and Xiao Wang and Fan Zhang and Xiaoya Zhou and Dengdi Sun and Wanli Lyu and Qingquan Yang and Jin Tang},
      year={2026},
      eprint={2508.02411},
      archivePrefix={arXiv},
      primaryClass={cs.CV}
}

@article{chen2026fusionmmt,
  title={FusionMMT: A Unified Multimodal and Multitask Learning Framework for Nuclear Fusion},
  author={Chen, Qiang and Wang, Xiao and Yang, Qingquan and Si, Hao and Yan, Zikang and Chen, Meiwen and Xu, Guosheng and Tang, Jin},
  journal={arXiv preprint arXiv:2609.26095},
  year={2026}
}

@article{Kim2025TSF,
  author  = {Kim, Jongseon and Kim, Hyungjoon and
             Kim, Hyun Gi and Lee, Dongjun and Yoon, Sungroh},
  title   = {A Comprehensive Survey of Deep Learning for
             Time Series Forecasting: Architectural Diversity
             and Open Challenges},
  journal = {Artificial Intelligence Review},
  volume  = {58},
  pages   = {216},
  year    = {2025},
  doi     = {10.1007/s10462-025-11223-9}
}

@article{wang2025fault,
 title = {Fault detection of line-averaged plasma density on EAST using LightGBM},
journal = {Fusion Engineering and Design},
volume = {211},
pages = {114772},
year = {2025},
issn = {0920-3796},
doi = {10.1016/j.fusengdes.2024.114772},
author = {Yucheng Wang and Wenhui Hu and Bingjia Xiao and Qiping Yuan and Ruirui Zhang}
}

@article{Houssein2025Artificial,
  author  = {Houssein, Essam H. and
             Mohamed, Meran and
             Younis, Eman M. G. and
             Mohamed, Waleed M.},
  title   = {Artificial Intelligence and Classical Statistical Models for Time Series Forecasting: A Comprehensive Review},
  journal = {Journal of Big Data},
  year    = {2025},
  volume  = {12},
  pages   = {271},
  doi     = {10.1186/s40537-025-01318-z}
}

@article{ARIMA,
  title   = {Distribution of residual autocorrelations in autoregressive-integrated moving average time series models},
  author  = {Box, George E. P. and Pierce, David A.},
  journal = {Journal of the American Statistical Association},
  volume  = {65},
  number  = {332},
  pages   = {1509--1526},
  year    = {1970}
}

@inproceedings{TeCh,
  author    = {Yu, Guoqi and Wang, Juncheng and Yang, Chen and Qin, Jing and Aviles-Rivero, Angelica and Wang, Shujun},
  title     = {Decentralized Attention Fails Centralized Signals: Rethinking Transformers for Medical Time Series},
  booktitle = {International Conference on Learning Representations (ICLR)},
  year      = {2026}
}

@inproceedings{DCRNN,
  author    = {Li, Yaguang and Yu, Rose and Shahabi, Cyrus and Liu, Yan},
  title     = {Diffusion Convolutional Recurrent Neural Network: Data-Driven Traffic Forecasting},
  booktitle = {International Conference on Learning Representations (ICLR)},
  year      = {2018}
}

@inproceedings{STGCN,
  author    = {Yu, Bing and Yin, Haoteng and Zhu, Zhanxing},
  title     = {Spatio-Temporal Graph Convolutional Networks: A Deep Learning Framework for Traffic Forecasting},
  booktitle = {Proceedings of the Twenty-Seventh International Joint Conference on Artificial Intelligence (IJCAI)},
  pages     = {3634--3640},
  year      = {2018},
  doi       = {10.24963/ijcai.2018/505}
}

@inproceedings{WaveNet,
  author    = {Wu, Zonghan and Pan, Shirui and Long, Guodong and Jiang, Jing and Zhang, Chengqi},
  title     = {Graph {WaveNet} for Deep Spatial-Temporal Graph Modeling},
  booktitle = {Proceedings of the Twenty-Eighth International Joint Conference on Artificial Intelligence (IJCAI)},
  pages     = {1907--1913},
  year      = {2019},
  doi       = {10.24963/ijcai.2019/264}
}

@inproceedings{MTGNN,
  author    = {Wu, Zonghan and Pan, Shirui and Long, Guodong and Jiang, Jing and Chang, Xiaojun and Zhang, Chengqi},
  title     = {Connecting the Dots: Multivariate Time Series Forecasting with Graph Neural Networks},
  booktitle = {Proceedings of the 26th ACM SIGKDD International Conference on Knowledge Discovery \& Data Mining},
  pages     = {753--763},
  year      = {2020}
}

@inproceedings{MTAD-GAT,
  author    = {Zhao, Hang and Wang, Yujing and Duan, Juanyong and Huang, Congrui and Cao, Defu and Tong, Yunhai and Xu, Bixiong and Bai, Jing and Tong, Jie and Zhang, Qi},
  title     = {Multivariate Time-series Anomaly Detection via Graph Attention Network},
  booktitle = {2020 IEEE International Conference on Data Mining (ICDM)},
  pages     = {841--850},
  year      = {2020}
}

@inproceedings{GDN,
  author    = {Deng, Ailin and Hooi, Bryan},
  title     = {Graph Neural Network-Based Anomaly Detection in Multivariate Time Series},
  booktitle = {Proceedings of the AAAI Conference on Artificial Intelligence},
  volume    = {35},
  number    = {5},
  pages     = {4027--4035},
  year      = {2021}
}

@inproceedings{GRIN,
  author    = {Cini, Andrea and Marisca, Ivan and Alippi, Cesare},
  title     = {Filling the {G\_ap\_s}: Multivariate Time Series Imputation by Graph Neural Networks},
  booktitle = {International Conference on Learning Representations (ICLR)},
  year      = {2022}
}

@article{MTS2Graph,
  author  = {Younis, Raneen and Hakmeh, Abdul and Ahmadi, Zahra},
  title   = {{MTS2Graph}: Interpretable multivariate time series classification with temporal evolving graphs},
  journal = {Pattern Recognition},
  volume  = {152},
  pages   = {110486},
  month   = aug,
  year    = {2024},
  doi     = {10.1016/j.patcog.2024.110486}
}

@article{kates2019predicting,
  author  = {Kates-Harbeck, Julian and Svyatkovskiy, Alexey and Tang, William M.},
  title   = {Predicting Disruptive Instabilities in Controlled Fusion Plasmas through Deep Learning},
  journal = {Nature},
  volume  = {568},
  number  = {7753},
  pages   = {526--531},
  year    = {2019},
  doi     = {10.1038/s41586-019-1116-4}
}

@article{degrave2022magnetic,
  author  = {Degrave, Jonas and Felici, Federico and Buchli, Jonas and Neunert, Michael and Tracey, Brendan and Carpanese, Francesco and Ewalds, Timo and Hafner, Roland and Abdolmaleki, Abbas and de las Casas, Diego and others},
  title   = {Magnetic Control of Tokamak Plasmas through Deep Reinforcement Learning},
  journal = {Nature},
  volume  = {602},
  number  = {7897},
  pages   = {414--419},
  year    = {2022}
}

@article{lu2023fast,
  author  = {Lu, Jingjing and Hu, Youjun and Xiang, Nong and Sun, Youwen},
  title   = {Fast Equilibrium Reconstruction by Deep Learning on {EAST} Tokamak},
  journal = {AIP Advances},
  volume  = {13},
  number  = {7},
  pages   = {075007},
  year    = {2023}
}

@article{correa2024deep,
  author  = {Correa, Ricardo and Farias, Gonzalo and Fabregas, Ernesto and Dormido-Canto, Sebasti{\'a}n and Pastor, Ignacio and Vega, Jesus},
  title   = {Deep Learning Models to Reduce Stray Light in {TJ-II} {Thomson} Scattering Diagnostic},
  journal = {Sensors},
  volume  = {24},
  number  = {9},
  pages   = {2764},
  year    = {2024},
  doi     = {10.3390/s24092764}
}

@article{vandeplassche2020fast,
  author  = {van de Plassche, K. L. and Citrin, J. and Bourdelle, C. and Camenen, Y. and Casson, F. J. and Dagnelie, V. I. and Felici, F. and Ho, A. and Van Mulders, S. and Others},
  title   = {Fast Modeling of Turbulent Transport in Fusion Plasmas Using Neural Networks},
  journal = {Physics of Plasmas},
  volume  = {27},
  number  = {2},
  pages   = {022310},
  year    = {2020},
  doi     = {10.1063/1.5134126}
}

@article{kan2024density,
  title   = {Density profile reconstruction with PIDP-KAN model training based on polarimeter–interferometer measurement on EAST},
  author  = {Shen, Haobo and Liu, Haiqing and Lian, Hui and Hao, Yanbin and Wang, Shouxin and Li, Haoran and Wan, Minjie and Kong, Xiaofang and Gu, Guohua},
  journal = {Plasma Science and Technology},
  volume  = {27},
  number  = {7},
  pages   = {075101},
  year    = {2025},
  doi     = {10.1088/2058-6272/adca8e}
}

@article{zhang2023phase,
  author  = {Wang, Y. F. and Hanada, K. and Sakurai, D. and Liu, H. Q. and Lan, T. and Gao, X. and Wu, X. H.},
  title   = {Phase jump detection and correction based on the support vector machine},
  journal = {Plasma Physics and Controlled Fusion},
  volume  = {65},
  number  = {6},
  pages   = {065001},
  year    = {2023},
  doi     = {10.1088/1361-6587/accaa2}
}

@inproceedings{AGCRN,
  author    = {Bai, Lei and Yao, Lina and Li, Can and Wang, Xianzhi and Wang, Can},
  title     = {Adaptive Graph Convolutional Recurrent Network for Traffic Forecasting},
  booktitle = {Advances in Neural Information Processing Systems},
  volume    = {33},
  pages     = {17804--17815},
  year      = {2020}
}

@inproceedings{GTS,
  author    = {Shang, Chao and Chen, Jie and Bi, Jinbo},
  title     = {Discrete Graph Structure Learning for Forecasting Multiple Time Series},
  booktitle = {International Conference on Learning Representations (ICLR)},
  year      = {2021}
}

@article{DGCRN,
  author  = {Li, Fuxian and Feng, Jie and Yan, Huan and Jin, Guangyin and Yang, Fan and Sun, Funing and Jin, Depeng and Li, Yong},
  title   = {Dynamic Graph Convolutional Recurrent Network for Traffic Prediction: Benchmark and Solution},
  journal = {ACM Transactions on Knowledge Discovery from Data},
  volume  = {17},
  number  = {1},
  pages   = {9:1--9:21},
  year    = {2023},
  doi     = {10.1145/3532611}
}

@inproceedings{STFGNN,
  author    = {Li, Mengzhang and Zhu, Zhanxing},
  title     = {Spatial-Temporal Fusion Graph Neural Networks for Traffic Flow Forecasting},
  booktitle = {Proceedings of the AAAI Conference on Artificial Intelligence},
  volume    = {35},
  number    = {5},
  pages     = {4189--4196},
  year      = {2021},
  doi       = {10.1609/aaai.v35i5.16542}
}

@inproceedings{StemGNN,
  author    = {Cao, Defu and Wang, Yujing and Duan, Juanyong and Zhang, Ce and Zhu, Xia and Huang, Congrui and Tong, Yunhai and Xu, Bixiong and Bai, Jing and Tong, Jie and Zhang, Qi},
  title     = {Spectral Temporal Graph Neural Network for Multivariate Time-series Forecasting},
  booktitle = {Advances in Neural Information Processing Systems},
  volume    = {33},
  pages     = {17766--17778},
  year      = {2020}
}

@inproceedings{STGODE,
  author    = {Fang, Zheng and Long, Qingqing and Song, Guojie and Xie, Kunqing},
  title     = {Spatial-Temporal Graph {ODE} Networks for Traffic Flow Forecasting},
  booktitle = {Proceedings of the 27th ACM SIGKDD Conference on Knowledge Discovery \& Data Mining},
  pages     = {364--373},
  year      = {2021},
  doi       = {10.1145/3447548.3467430}
}

@inproceedings{GReLeN,
  author    = {Zhang, Weiqi and Zhang, Chen and Tsung, Fugee},
  title     = {{GRELEN}: Multivariate Time Series Anomaly Detection from the Perspective of Graph Relational Learning},
  booktitle = {Proceedings of the Thirty-First International Joint Conference on Artificial Intelligence (IJCAI)},
  pages     = {2390--2397},
  year      = {2022},
  doi       = {10.24963/ijcai.2022/332}
}

@inproceedings{SPIN,
  author    = {Marisca, Ivan and Cini, Andrea and Alippi, Cesare},
  title     = {Learning to Reconstruct Missing Data from Spatiotemporal Graphs with Sparse Observations},
  booktitle = {Advances in Neural Information Processing Systems},
  volume    = {35},
  pages     = {32069--32082},
  year      = {2022},
  doi       = {10.52202/068431-2324}
}

@inproceedings{PriSTI,
  author    = {Liu, Mingzhe and Huang, Han and Feng, Hao and Sun, Leilei and Du, Bowen and Fu, Yanjie},
  title     = {{PriSTI}: A Conditional Diffusion Framework for Spatiotemporal Imputation},
  booktitle = {2023 IEEE 39th International Conference on Data Engineering (ICDE)},
  pages     = {1927--1939},
  year      = {2023},
  doi       = {10.1109/ICDE55515.2023.00150}
}

@article{TodyNet,
  author  = {Liu, Huaiyuan and Yang, Donghua and Liu, Xianzhang and Chen, Xinglei and Liang, Zhiyu and Wang, Hongzhi and Cui, Yong and Gu, Jun},
  title   = {{TodyNet}: Temporal dynamic graph neural network for multivariate time series classification},
  journal = {Information Sciences},
  volume  = {677},
  pages   = {120914},
  month   = aug,
  year    = {2024},
  doi     = {10.1016/j.ins.2024.120914}
}

@article{GNN4TSSurvey,
  author  = {Jin, Ming and Koh, Huan Yee and Wen, Qingsong and Zambon, Daniele and Alippi, Cesare and Webb, Geoffrey I. and King, Irwin and Pan, Shirui},
  title   = {A Survey on Graph Neural Networks for Time Series: Forecasting, Classification, Imputation, and Anomaly Detection},
  journal = {IEEE Transactions on Pattern Analysis and Machine Intelligence},
  volume  = {46},
  number  = {12},
  pages   = {10466--10485},
  month   = dec,
  year    = {2024},
  doi     = {10.1109/TPAMI.2024.3443141}
}

@inproceedings{ASTGCN,
  author    = {Guo, Shengnan and Lin, Youfang and Feng, Ning and Song, Chao and Wan, Huaiyu},
  title     = {Attention Based Spatial-Temporal Graph Convolutional Networks for Traffic Flow Forecasting},
  booktitle = {Proceedings of the AAAI Conference on Artificial Intelligence},
  volume    = {33},
  number    = {01},
  pages     = {922--929},
  month     = jul,
  year      = {2019},
  doi       = {10.1609/aaai.v33i01.3301922}
}

@inproceedings{wang2024timemixer,
  author    = {Wang, Shiyu and Wu, Haixu and Shi, Xiaoming and Hu, Tengge and Luo, Huakun and Ma, Lintao and Zhang, James Y. and Zhou, Jun},
  title     = {{TimeMixer}: Decomposable Multiscale Mixing for Time Series Forecasting},
  booktitle = {The Twelfth International Conference on Learning Representations},
  year      = {2024}
}

@inproceedings{choi2024conditional,
  author    = {Choi, MinGyu and Lee, Changhee},
  title     = {Conditional Information Bottleneck Approach for Time Series Imputation},
  booktitle = {The Twelfth International Conference on Learning Representations},
  year      = {2024}
}

@inproceedings{CrossLinear,
  author    = {Zhou, Pengfei and Liu, Yunlong and Liang, Junli and Song, Qi and Li, Xiangyang},
  title     = {{CrossLinear}: Plug-and-Play Cross-Correlation Embedding for Time Series Forecasting with Exogenous Variables},
  booktitle = {Proceedings of the 31st ACM SIGKDD Conference on Knowledge Discovery and Data Mining},
  publisher = {Association for Computing Machinery},
  address   = {New York, NY, USA},
  pages     = {4120--4131},
  year      = {2025},
  doi       = {10.1145/3711896.3736899}
}

@inproceedings{liu2025timerxl,
  author    = {Liu, Yong and Qin, Guo and Huang, Xiangdong and Wang, Jianmin and Long, Mingsheng},
  title     = {{Timer-XL}: Long-Context Transformers for Unified Time Series Forecasting},
  booktitle = {The Thirteenth International Conference on Learning Representations},
  year      = {2025}
}

@inproceedings{qiu2025duet,
  author    = {Qiu, Xiangfei and Wu, Xingjian and Lin, Yan and Guo, Chenjuan and Hu, Jilin and Yang, Bin},
  title     = {{DUET}: Dual Clustering Enhanced Multivariate Time Series Forecasting},
  booktitle = {Proceedings of the 31st ACM SIGKDD Conference on Knowledge Discovery and Data Mining},
  publisher = {Association for Computing Machinery},
  address   = {New York, NY, USA},
  pages     = {1185--1196},
  year      = {2025},
  doi       = {10.1145/3690624.3709325}
}

@inproceedings{chen2026xlinear,
  author    = {Chen, Xinyang and Jin, Huidong and Huang, Yu and Feng, Zaiwen},
  title     = {{XLinear}: A Lightweight and Accurate MLP-Based Model for Long-Term Time Series Forecasting with Exogenous Inputs},
  booktitle = {Proceedings of the AAAI Conference on Artificial Intelligence},
  volume    = {40},
  number    = {24},
  pages     = {20325--20335},
  year      = {2026},
  doi       = {10.1609/aaai.v40i24.39121}
}

@inproceedings{seesawnet2026,
  author    = {Li, Hao and Zhang, Lu and Chong, Liu and Chen, Yankai and Wang, Pengyang and Zhou, Yingjie},
  title     = {{SeesawNet}: Towards Non-stationary Time Series Forecasting with Balanced Modeling of Common and Specific Dependencies},
  booktitle = {Proceedings of the Thirty-Fifth International Joint Conference on Artificial Intelligence},
  year      = {2026}
}

@inproceedings{HDMixer,
  author    = {Huang, Qihe and Shen, Lei and Zhang, Ruixin and Cheng, Jiahuan and Ding, Shouhong and Zhou, Zhengyang and Wang, Yang},
  title     = {{HDMixer}: Hierarchical Dependency with Extendable Patch for Multivariate Time Series Forecasting},
  booktitle = {Proceedings of the AAAI Conference on Artificial Intelligence},
  volume    = {38},
  number    = {11},
  pages     = {12608--12616},
  year      = {2024},
  doi       = {10.1609/aaai.v38i11.29155}
}

@article{zou2016point,
  author  = {Zou, Z. Y. and Liu, H. Q. and Ding, W. X. and Brower, D. L. and Li, W. M. and Lan, T. and Zeng, L. and Yao, Y. and Yang, Y. and Jie, Y. X.},
  title   = {Opto-Mechanical Systems Design for Polarimeter-Interferometer on {EAST}},
  journal = {Fusion Engineering and Design},
  volume  = {112},
  pages   = {251--256},
  year    = {2016},
  doi     = {10.1016/j.fusengdes.2016.09.016}
}

@article{zhu2018point,
  author  = {Zhu, X. and Zeng, L. and Liu, H. Q. and Jie, Y. X. and Yang, Y. and Gao, X.},
  title   = {Density Profile Evolution on {EAST} Tokamak by the Polarimeter/Interferometer System},
  journal = {Fusion Engineering and Design},
  volume  = {131},
  pages   = {29--32},
  year    = {2018},
  doi     = {10.1016/j.fusengdes.2018.04.036}
}

@article{tdgs2018,
  author  = {Lan, Ting and Liu, Jian and Qin, Hong and Xu, Lin Li},
  title   = {Time-Domain Global Similarity Method for Automatic Data Cleaning for Multi-Channel Measurement Systems in Magnetic Confinement Fusion Devices},
  journal = {Computer Physics Communications},
  volume  = {234},
  pages   = {159--166},
  year    = {2019},
  doi     = {10.1016/j.cpc.2018.07.014}
}

@article{rttdgs2026,
  author  = {Yang, L. F. and Lan, T. and Wang, S. X. and Zhang, Y. and Liu, H. Q. and Jie, Y. X. and {EAST Team}},
  title   = {Real-Time Data Cleaning Method for Multi-Channel Diagnostic Systems Based on Machine Learning on {EAST} Tokamak},
  journal = {Plasma Physics and Controlled Fusion},
  volume  = {68},
  number  = {1},
  pages   = {015033},
  year    = {2026},
  doi     = {10.1088/1361-6587/ae3857}
}

@inproceedings{chen2023sb,
  author    = {Chen, Yu and Deng, Wei and Fang, Shikai and Li, Fengpei and Yang, Nicole Tianjiao and Zhang, Yikai and Rasul, Kashif and Zhe, Shandian and Schneider, Anderson and Nevmyvaka, Yuriy},
  title     = {Provably Convergent {Schr\"{o}dinger} Bridge with Applications to Probabilistic Time Series Imputation},
  booktitle = {Proceedings of the 40th International Conference on Machine Learning},
  series    = {Proceedings of Machine Learning Research},
  volume    = {202},
  pages     = {4485--4513},
  year      = {2023}
}

@inproceedings{tashiro2021csdi,
  author    = {Tashiro, Yusuke and Song, Jiaming and Song, Yang and Ermon, Stefano},
  title     = {{CSDI}: Conditional Score-Based Diffusion Models for Probabilistic Time Series Imputation},
  booktitle = {Advances in Neural Information Processing Systems},
  volume    = {34},
  pages     = {24804--24816},
  year      = {2021}
}

@article{hamdouche2023sb,
  author  = {Hamdouche, Mohamed and Henry-Labord{\`{e}}re, Pierre and Pham, Huy{\^{e}}n},
  title   = {Nonparametric Generative Modeling for Time Series via {Schr\"{o}dinger} Bridge},
  journal = {Journal of Machine Learning Research},
  volume  = {27},
  number  = {58},
  pages   = {1--23},
  year    = {2026}
}

@inproceedings{park2026timebridge,
  author    = {Park, Jinseong and Lee, Seungyun and Jeong, Woojin and Choi, Yujin and Lee, Jaewook},
  title     = {{TimeBridge}: Better Diffusion Prior Design with Bridge Models for Time Series Generation},
  booktitle = {Proceedings of the 32nd ACM SIGKDD Conference on Knowledge Discovery and Data Mining},
  series    = {KDD '26},
  pages     = {1135--1146},
  year      = {2026},
  doi       = {10.1145/3770854.3780195}
}

@inproceedings{jiang2024sagdfn,
    author    = {Jiang, Yue and Li, Xiucheng and Chen, Yile and Liu, Shuai and Kong, Weilong and Lentzakis, Antonis F. and Cong, Gao},
    title     = {{SAGDFN}: A Scalable Adaptive Graph Diffusion Forecasting Network for Multivariate Time Series Forecasting},
    booktitle = {2024 IEEE 40th International Conference on Data Engineering (ICDE)},
    year      = {2024}
}

@inproceedings{sun2025collaborative,
    author    = {Sun, Yu and Yang, Xinyu and Song, Shaoxu and Zhang, Ying and Yuan, Xiaojie},
    title     = {Collaborative Imputation for Multivariate Time Series with Convergence Guarantee},
    booktitle = {2025 IEEE 41st International Conference on Data Engineering (ICDE)},
    pages     = {1111--1124},
    year      = {2025},
    doi       = {10.1109/ICDE65448.2025.00088}
}
}

% that's all folks
\end{document}